\documentclass[aps,prb,reprint,superscriptaddress,longbibliography]{revtex4-2}
\usepackage[T1]{fontenc}
\usepackage{lmodern}
\usepackage{amsmath,amssymb,bm}
\usepackage{booktabs}
\usepackage{multirow}
\usepackage{tabularx}
\usepackage{graphicx}
\usepackage{xcolor}
\usepackage{tikz}
\usetikzlibrary{arrows.meta}
\definecolor{darkred}{rgb}{0.55,0.0,0.0}
\usepackage[colorlinks=true,citecolor=darkred,linkcolor=blue,urlcolor=blue]{hyperref}
\usepackage{microtype}
\usepackage{physics}

\begin{document}
\title{Determining the Pauli limit in UTe$_2$ from momentum-dependent $g$-factor}
\date{\today}
\author{Haoting Xu}
\affiliation{Department of Physics, University of Toronto, 60 St. George St., Toronto, Ontario, Canada M5S 1A7}
\author{Étienne B.-Blanchet}
\affiliation{Department of Physics, University of Toronto, 60 St. George St., Toronto, Ontario, Canada M5S 1A7}
\author{Hae-Young Kee}
\email{hy.kee@utoronto.ca}
\affiliation{Department of Physics, University of Toronto, 60 St. George St., Toronto, Ontario, Canada M5S 1A7}
\affiliation{Canadian Institute for Advanced Research, CIFAR Program in Quantum Materials, Toronto, Ontario, Canada M5G 1M1}

\begin{abstract}
\noindent\textbf{\large Abstract} \par
\noindent An upper critical field exceeding the conventional Pauli limit is often regarded as evidence for spin-triplet superconductivity. However, this argument assumes an electronic $g$-factor close to the uniform free-electron value. Here we investigate UTe$_2$, a leading candidate for spin-triplet superconductivity, by constructing local $f^2$ and $f^3$ many-body states under a $D_{2h}$ crystal field and incorporating their hybridization with U $d$ and Te $p$ orbitals. We find a highly anisotropic and momentum-dependent $g$-factor, strongly suppressed along the $b$-axis through cancellation of magnetic moments of different orbital components. Self-consistent gap-equation calculations for $s$-wave spin-singlet pairing in a Zeeman field yield a Pauli-limiting field of 40 T along this direction.  The momentum-dependent $g$-factor enables partial quasiparticle polarization, while maintaining a finite superconducting order parameter, a phenomenon we term intrinsic Zeeman type-II superconductivity. Our findings  call for a reassessment of pairing symmetry inferred from magnetic responses in strongly correlated spin-orbit-coupled superconductors. 
\end{abstract}

\maketitle

\noindent\textbf{\large Introduction} \par
\noindent
The search for chiral spin-triplet superconductivity has attracted considerable attention because of its potential to host non-Abelian zero modes in vortex cores~\cite{Read2000PRB,Ivanov2001PRL,Volovik1999JETPLett,Chubukov2003PRL,Stern2004PRB,Stone2006PRB,Gurarie2007PRB,Chung2007PRL,Vakaryuk2009PRL,Cheng2009PRL,Grosfeld2011PRB,Kallin2016RPP,Sato2017RPP,Rice1995JPCM,Luke1998Nature,Mackenzie2003RMP,Xia2006PRL,Jang2011Science,Maeno2012JPSJ,Kallin2012RPP,Mackenzie2017npjQM,Yasui2017PRB,Pustogow2019Nature,Chronister2021PNAS,Cai2022PRB,Maeno2024NatPhys,Mattoni2026NatCommun}, and its potential applications to topological quantum computing \cite{Kitaev2003AnnPhys,DasSarma2006PRB,Tewari2007PRL,Nayak2008RMP,Alicea2012RPP}. Despite extensive studies, its realization in solid-state materials remains an open question. Recently, UTe$_2$ has emerged as a leading candidate for spin-triplet superconductivity \cite{Ran2019Science,Aoki2019JPSJ,Jiao2020Nature,Hayes2021Science,Aoki2022JPCM,Ajeesh2023PRX,Theuss2024NatPhys,Wang2025NatPhys,Miao2020PRL}.
Nuclear magnetic resonance (NMR) Knight-shift measurements have been central to the debate. Early experiments reported little or no reduction in the Knight shift below $T_c$~\cite{Nakamine2019JPSJ,Nakamine2021PRB,Fujibayashi2022JPSJ}, suggesting that the spin susceptibility remains largely unchanged in the superconducting (SC) state. However, more recent measurements on ultraclean samples have reported a reduction in the Knight shift along all three crystallographic axes \cite{Matsumura2023JPSJ,Matsumura2026PRB}. Given the strong spin-orbit coupling in UTe$_2$, the interpretation of these observations in terms of the superconducting pairing symmetry remains an open question.

Another major argument for spin-triplet superconductivity in UTe$_2$ is its exceptionally large and highly anisotropic upper critical field, which substantially exceeds the conventional Pauli paramagnetic limit~\cite{Aoki2019JPSJ,Knebel2019JPSJ}. This behavior has often been interpreted as evidence for equal-spin pairing that avoids Pauli pair breaking. However, the conventional Pauli limit assumes a free-electron $g$-factor of approximately 2, whereas strong spin-orbit coupling, crystal-field effects, and multiorbital hybridization can substantially modify the effective $g$-factor in UTe$_2$. In particular, a momentum-dependent $g$-factor could enable qualitatively distinct magnetic responses in the superconducting state~\cite{Youn2012PRB,Chandra2013Nature,Chandra2015PRB,Skurativska2021PRR,Cavanagh2023PRB}, significantly enhancing the Pauli-limiting field even for spin-singlet pairing. This motivates a microscopic investigation of the electronic magnetic moments in UTe$_2$ to assess whether its large upper critical field necessarily implies spin-triplet pairing.

Here, we study local U $f^2$ and $f^3$ many-body states under the crystal field of $D_{2h}$ and incorporate their hybridization with U $d$ and Te $p$ orbitals. While the $d$ and $p$ orbitals form the Fermi surfaces, their hybridization with the $f$ states substantially reduces the effective $g$-factor near the Fermi level through partial cancellation between the magnetic moments of different orbital components. We find that the $g$-factor is strongly momentum dependent and highly anisotropic:  $g_a>g_c > g_b$, where subscripts $a$, $b$, and $c$ denote the crystallographic axes. 

Remarkably, the momentum-dependent $g$-factor gives rise to two characteristic Pauli fields, marking an onset of quasiparticle polarization at $H_{P1}$ and the complete suppression of the SC order parameter at $H_{P2}$. Between these fields, magnetization develops while the SC order parameter gradually decreases, in analogy with magnetic flux penetration in conventional type-II superconductors. We term this phenomenon intrinsic Zeeman type-II superconductivity. The resulting Pauli-limiting field for s-wave spin-singlet pairing in a Zeeman field exceeds 40 T along the $b$-axis, as obtained from  the self-consistent gap-equation calculations. Our findings reveal a distinct microscopic mechanism for large upper critical fields in strongly correlated spin-orbit-coupled superconductors. 

Below, we first introduce a tight-binding model of the Te $p$ and U $d$ orbitals that form the Fermi surfaces. We then examine crystal-field effects and construct local many-body wave functions for the U $f^2$ and $f^3$ configurations. Incorporating their hybridization with the itinerant electrons, we determine the resulting effective momentum-dependent $g$-factors. Finally, by solving the self-consistent gap-equation for s-wave spin-singlet pairing, we present the evolution of SC order parameter and magnetization in a Zeeman field.

\begin{figure*}
    \centering \includegraphics[width=\linewidth]{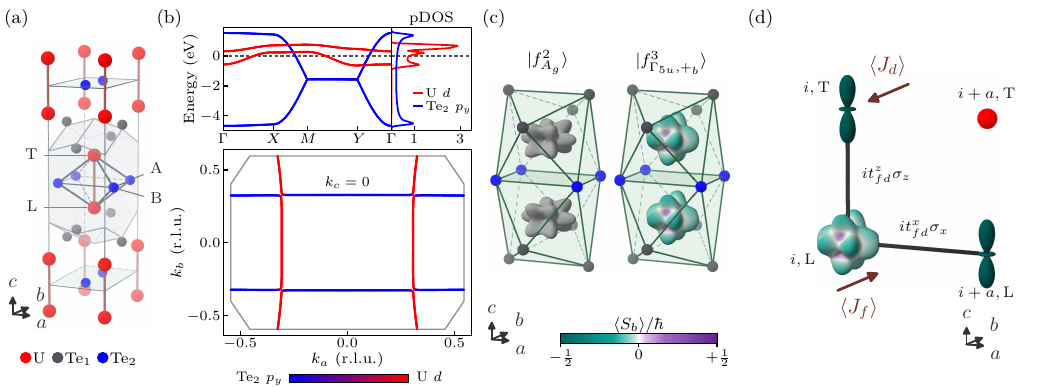}
    \caption{Local orbitals and conduction bands of UTe$_2$. (a) Conventional unit cell, with the primitive cell shaded gray. 
    (b) Conduction-band dispersion, partial density of states (pDOS), and $k_c=0$ Fermi surface of the tight-binding model. Orbital weights are highlighted for U $d$ (red) and Te$_2$ $p_y$ (blue).
    (c) Wavefunctions of the local $\vert f^2_{A_g}\rangle$ and $\vert f^3_{\Gamma_{5u},+_b}\rangle$ states. Radial distance represents the angular electron density, colored by the spin projection along the $b$ axis. (d) Hybridization of the $f^3$ state at $(i,\mathrm L)$ with adjacent spin-down $d_{z^2}$ orbitals along $c$ and $+a$. While both states have a negative net spin along $b$, the arrows indicate their oppositely aligned total angular momentum.  }
    \label{fig:orbital-lattice-hybridization}
\end{figure*}

\vspace{0.5em}
\noindent\textbf{\large Results} \par
\noindent\textbf{Electronic structure of UTe$_2$} \par \noindent
Density functional theory (DFT) calculations show that the Fermi surfaces (FSs) are dominated by U $d_{z^2}$ and Te$_2$ $p_y$ orbitals. For a given Kramers pseudospin $s$ and momentum $\vb{k}$, we introduce the basis $(d_{\mathrm{L}\vb{k}s},d_{\mathrm{T}\vb{k}s},p_{\mathrm{A}\vb{k}s},p_{\mathrm{B}\vb{k}s})^{\mathsf{T}}$, where $d$ and $p$ denote annihilation operators for the U $d_{z^2}$ and Te$_2$ $p_y$ orbitals, respectively. The indices $\mathrm{T}$ and $\mathrm{L}$ label the upper and lower U sites within a primitive cell, while $\mathrm{A}$ and $\mathrm{B}$ label the two Te$_2$ sublattices, as shown in Fig.~\ref{fig:orbital-lattice-hybridization}(a). The tight-binding Hamiltonian takes the form
\begin{equation}
\label{eq:conduction}
\mathcal H_{d,p}(\vb{k})=
\begin{pmatrix}
H_d^{ }(\vb{k})&H_{dp}^{ }(\vb{k})\\
[H_{dp}^{ }(\vb{k})]^\dagger&H_p^{ }(\vb{k})
\end{pmatrix},
\end{equation}
where $H_d(\vb{k})$ acts on $(d_{\mathrm{L}\vb{k}s},d_{\mathrm{T}\vb{k}s})^{\mathsf{T}}$, $H_p(\vb{k})$ acts on the Te$_2$ sublattices, and $H_{dp}(\vb{k})$ describes their inter-orbital hopping. Details of the model parameters are provided in the Supplemental Material (SM). The conduction $d$ and $p$ electrons have a $g$-factor of 2, as their angular momentum is quenched. 

To establish the baseline charge distribution before $f$-electron hybridization, we perform DFT calculations with the U $5f^2$ configuration fixed in the core, obtaining results consistent with Refs.~\cite{Ishizuka2021PRB,Christovam2024PRR,Theuss2024NatPhys}. Relative to the $6d^0$, $5f^2$, and $5p^6$ ionic limit, an internal transfer of $0.65$ electrons per formula unit from the Te$_2$ $p_y$ orbitals to U establishes charge-neutral fillings of $n_{p_y} = 1.35$ (out of $2$, corresponds to a  hole density of 0.65) and $n_{d_{z^2}}  = 0.65$ per formula unit, neglecting $f$-electron hybridization. These occupations are slightly modified when $f$-electron hybridization is included, as shown below. The $d$ electrons partially fill the bonding band resulting from the strong intracell bonding splitting within the U dimers. 
A positive hopping amplitude along the Te$_2$ chains renders the near-filled $p_y$ states bonding-like $(p_\mathrm{A}^\dagger + p_\mathrm{B}^\dagger)$. Together, these fillings and orbital characters yield two quasi-one-dimensional (1D) FS sheets that reproduce the DFT Fermi surface, as shown in Fig.~\ref{fig:orbital-lattice-hybridization}(b).

\vspace{0.5em}
\noindent\textbf{Local many-body states of U under crystal field  $D_{2h}$} \par \noindent
The crystal electric field (CEF) generated by the surrounding Te ligands splits the U $5f^2$ and $5f^3$ atomic multiplets and determines the wavefunctions and magnetic anisotropy of their lowest states. 
We diagonalize the point-charge CEF Hamiltonian within the $5f^2$, $J=4$, and $5f^3$, $J=9/2$, manifolds using PyCrystalField \cite{Scheie2021JAC}. The lowest levels are an even-parity $f^2_{A_g}$ singlet and an odd-parity $f^3_{\Gamma_{5u}}$ Kramers doublet. These multi-electron wavefunctions are illustrated in Fig. \ref{fig:orbital-lattice-hybridization}(c) where color represents the pseudospin-projection on the $b$-axis.
In the $\hat{c}$-axis quantized basis, with $(x,y,z)=(a,b,c)$ and $\lvert m\rangle\equiv\lvert  J,m_z=m\rangle$, their wavefunctions are
\begingroup\small
\begin{equation}
\begin{aligned}
\lvert  f^2_{A_g}\rangle&=a_4(\lvert  -4\rangle+\lvert  4\rangle)+a_2(\lvert  -2\rangle+\lvert  2\rangle)+a_0\lvert  0\rangle,\\
\lvert  f^3_{\Gamma_{5u},\pm_c}\rangle&=b_9\lvert  \pm\tfrac92\rangle+b_5\lvert  \pm\tfrac52\rangle+b_1\lvert  \pm\tfrac12\rangle+b_3\lvert  \mp\tfrac32\rangle+b_7\lvert  \mp\tfrac72\rangle.\\
\end{aligned}
\label{eq:local-f-states}
\end{equation}
\endgroup
The $f^2$-singlet transforms as $A_g$, the fully symmetric even-parity representation of $D_{2h}$, while the $f^3$-doublet transforms as $\Gamma_{5u}$, the odd-parity two-dimensional spinor representation of its double group.
 The $g$-factor of the $A_g$ is 0, while $\Gamma_{5u}$ leads to $(g_{\Gamma_{5u},a}, g_{\Gamma_{5u},b}, g_{\Gamma_{5u},c}) = (-3.0638,0.8874,2.4439)$.  Details of the coefficients and their derivations are provided in SM.

\vspace{0.5em}
\noindent\textbf{From hybridization with conduction electrons to Periodic Anderson model } \par \noindent
We now examine how hybridization between the $f$ and conduction electrons gives rise to an anisotropic $g$-factor. 
To incorporate the mixed-valence nature of U ions in UTe$_2$, we consider local charge fluctuations between the $f^2$ and $f^3$ configurations mediated by hybridization with the neighboring Te $p$ (or U $d$) orbitals. An electron hopping from a Te $p$ orbital to a U $f$ orbital converts the local $f^2$ configuration into an $f^3$ configuration, while the reverse process restores the $f^2$ configuration. Unlike conventional hybridization between single-particle orbitals, the hybridization matrix elements in our model are determined by the transitions between local many-body states. 

To express this process, we introduce a Hubbard operator that converts $f^2_{A_{g}}$ to $f^3_{\Gamma_5u,s}$ states such as 
$X^\dagger_{is} \equiv \bigl\lvert f^3_{\Gamma_{5u},s}\bigr\rangle_i{\vphantom{\bigr\rangle}}_i \bigl\langle f^2_{A_g}\bigr\rvert$, where $s=\pm$ labels the Kramers doublet components.
The projected hybridization Hamiltonian, for example, describing the hopping between U $f$ and Te $p$ orbitals between sites $i$ and $j$ is given by
\begin{equation}
H_{fp}= \sum_{ij,l,s,\sigma} t^0_{ij}
\bigl\langle f^3_{\Gamma_{5u},s}\bigr\rvert f^\dagger_{i\sigma}\bigl\lvert f^2_{A_{g}}\bigr\rangle
X^\dagger_{is}p_{j\sigma}
+\mathrm{h.c.}
\end{equation}
where $t^0_{ij}$ denotes the bare hopping integral, with orbital indices suppressed for simplicity. We obtain $t_{ij}^0$ from our DFT calculations in agreement with Ref. \cite{Theuss2024NatPhys} (see SM for their estimation).

The Hubbard operator $X^\dagger_{is}$ is fermionic, as it changes the local electron number by one, but does not obey canonical fermionic anticommutation relations. \cite{Coleman1984PRB,Coleman2015CUP} To represent this operator in terms of canonical creation and annihilation operators, we introduce a slave boson $\Phi_i$ and an auxiliary fermion $\eta_{is}$ associated with the local $f^2$ singlet and $f^3$ Kramers doublet, respectively. The Hubbard operator is expressed as $X^\dagger_{is}=\eta^\dagger_{is}\Phi_i$, subject to the local constraint,
\begin{equation}
\label{eq:local_constraint}
    \Phi_i^\dagger \Phi_i+\sum_s\eta^\dagger_{is}\eta_{is}=1. 
\end{equation}
The $\eta$ operators obey the canonical anticommutation relations $\{\eta_{i   s},\eta^\dagger_{i '  s'}\}=\delta_{i ,i '}\delta_{ss'}$ and $\{\eta_{i  s},\eta_{i '  s'}\}=0$. 

Within the slave-boson mean-field approximation \cite{Coleman1987PRB,Millis1987PRB}, we replace $\Phi_i$ by a uniform mean-field amplitude $\Phi$, yielding an effective quadratic Hamiltonian describing the hybridization between the canonical fermions $\eta_{is}$ and the itinerant electrons, with the local constraint enforced on average. Henceforth, we use the effective hopping amplitude $t_{ij} \equiv \Phi \; t^0_{ij} \bigl\langle f^3_{\Gamma_5,s}\bigr\rvert f^\dagger_{i\sigma}\bigl\lvert f^2_{A_{g}}\bigr\rangle$, which incorporates the bosonic mean-field amplitude $\Phi$. Below, we determine $\Phi$ from the average $\eta$-fermion occupation per U site, $\langle n_\eta\rangle$, using the effective hopping parameters.

To take into account two U ions in a unit cell, from now on $i$ denotes a primitive unit cell and we introduce $l = \mathrm{L}, \mathrm{T}$ which labels the lower (L) and top (T) U ions in a unit cell. The projected $f$--$p$ hybridization on the eight U--Te$_2$ bonds per primitive cell is
\begin{equation}
\begin{aligned}
H_{fp}={}&\sum_{\substack{i,l,m,s,s'\\j=i,i-a}}
\Bigl[(2\delta_{ij}-1)\bigl(t_{fp,lm}^{xz}I+i t_{fp,lm}^{xy}\sigma^x\bigr)\\
&+i t_{fp,lm}^{\mathcal{I}}\sigma^y+i t_{fp,lm}^{yz}\sigma^z\Bigr]_{ss'}
\eta^\dagger_{ils} p_{jms'}+\mathrm{h.c.},
\end{aligned}
\label{eq:fp-projected-hopping}
\end{equation}
where $t^\alpha_{fp,lm}$ with $\alpha=\mathcal{I}, xz, xy, yz,$ represents the effective hopping parameters (their relation to the bare hopping parameters is given in SM) and $m=\mathrm{A},\mathrm{B}$ labels the two Te$_2$ sublattices, with site $\mathrm{A}$ at positive $a$ and $b$ relative to the lower U site in the same cell, as shown in Fig.~\ref{fig:orbital-lattice-hybridization}(a). The index $j$ selects the nearest-neighbour cells, and $I$ is the identity in Kramers space. The superscripts on the real hopping amplitudes denote their spatial symmetries. Their signs depend on the sublattice indices $l$ and $m$ as dictated by the $D_{2h}$ operations. For example, exchanging the Te$_2$ sublattices ($\mathrm{A} \leftrightarrow \mathrm{B}$) corresponds to a mirror reflection $y \to -y$, which reverses the signs of the odd-in-$y$ amplitudes, yielding $t_{fp,l\mathrm{A}}^{xy} = -t_{fp,l\mathrm{B}}^{xy}$ and $t_{fp,l\mathrm{A}}^{yz} = -t_{fp,l\mathrm{B}}^{yz}$.

There is also hybridization between U $f$ and different sites U $d$ orbital. Keeping nearest-neighbor U--U bonds along the $a$ and $c$ axes, the projected $f$--$d$ hybridization Hamiltonian is
\begin{equation}
\begin{aligned}
H_{fd} &= t_{fd}^{x}\sum_{i,l,s,s'}(i\sigma^x)_{ss'}
\bigl(\eta^\dagger_{ils}d_{i+a,ls'}+d^\dagger_{ils}\eta_{i+a,ls'}\bigr)\\
&\quad + t_{fd}^{z}\sum_{i,s,s'}(i\sigma^z)_{ss'}
\bigl(\eta^\dagger_{i,\mathrm{L},s}d_{i,\mathrm{T},s'} + d^\dagger_{i,\mathrm{L},s}\eta_{i,\mathrm{T},s'}\bigr) + \mathrm{h.c.} . 
\end{aligned}
\label{eq:fd-projected-hopping}
\end{equation}
Here, $t_{fd}^{x}$ and $t_{fd}^{z}$ are real projected hopping parameters as illustrated in Fig. \ref{fig:orbital-lattice-hybridization}(d). The appearance of the pseudospin-dependent Pauli matrices, $i\sigma^x$ and $i\sigma^z$, is a consequence of the strong spin-orbit coupling intrinsic to the $f^2$ and $f^3$ multiplet wavefunctions. $H_{fd}$ is invariant under the $D_{2h}$ crystal symmetry (see the SM for a detailed symmetry analysis).

In addition to the hybridization terms, we need to account for the relative energies of the local $f^2$ and $f^3$ configurations. 
Taking the energy of the local $f^2$ singlet as the reference, we introduce a renormalized local energy $\epsilon_\eta$ associated with the $f^3$ Kramers doublet,
\begin{equation}
H_{f}=\sum_{i,l,s}\epsilon_{\eta} \eta^\dagger_{ils}\eta_{ils}.
\label{eq:local-f-hamiltonian}
\end{equation}
The total Hamiltonian of the system is given by
\begin{equation}
H=H_{d,p}+H_{f}+H_{fd}+H_{fp}.
\label{eq:full-hamiltonian}
\end{equation}
Together with the effective hybridization amplitudes, $\epsilon_\eta$ determines the relative weights of the $f^2$ and $f^3$ configurations and hence the average $f$-electron occupation as we will show below.

\vspace{0.5em}
\noindent\textbf{Large susceptibility and mixed-valence $f^2$ and $f^3$ configurations} \par \noindent
With the effective Hamiltonian established, we determine its single free parameter, the bare charge-fluctuation energy $\epsilon_\eta$, by benchmarking our model against the experimental magnetic susceptibility consistently reported in the literature \cite{Ran2019Science,Miyake2019JPSJ,Li2021JPSJ,Willa2021PRB}. While a large magnetic susceptibility often signals a heavy Fermi-surface effective mass, the local constraint, Eq.~\eqref{eq:local_constraint}, prohibits double occupancy of the $f^3$ configuration at each U site, yielding local $f^3$ moments that coexist with itinerant Fermi-surface states. In the dilute $f^3$ limit, the Fermi surface retains a small effective mass and contributes negligibly ($\sim$100 times smaller) to the susceptibility. The bulk magnetic response is therefore dominated by the local $f^3$ moments. Approximating their response as an ensemble of local moments, the molar susceptibility $\chi_\nu$ along crystallographic axis $\nu$ takes the Curie form,
\begin{equation}
\chi_\nu(T)=\frac{\langle n_\eta\rangle N_A(g_{\Gamma_{5u},\nu}\mu_B)^2}{4k_BT},
\label{eq:f3-curie-susceptibility}
\end{equation}
where $N_A$ is Avogadro's constant and $\langle n_\eta\rangle$ is the $f^3$ occupation per primitive cell. Matching this expression to the experimental susceptibility at $T=1.8$~K, $(\chi_a,\chi_b,\chi_c)_{\mathrm{exp}}=(0.053,0.0073,0.013)~\mathrm{emu}/(\mathrm{mol\, Oe})$ \cite{Ran2019Science}, gives a target occupation of $n_\eta \approx 0.13$ per U site, which is consistent with the dilute limit analysis. At this filling, we obtain $(\chi_a,\chi_b,\chi_c)=(0.065,0.0054,0.041)~\mathrm{emu}/(\mathrm{mol\, Oe})$, qualitatively capturing the magnetic anisotropy. This picture reconciles a small Fermi-surface effective mass~\cite{Miao2020PRL} with a large magnetic susceptibility~\cite{Ran2019Science,Miyake2019JPSJ,Li2021JPSJ,Willa2021PRB}.

Enforcing the target $n_\eta$ together with the charge-neutrality condition
fixes $\epsilon_\eta$ and self-consistently determines the chemical potential $\mu$. Solving the Hamiltonian with the effective hopping parameters under the constraint gives, 
\begin{equation}
\begin{aligned}
&\mu=-0.14~\mathrm{eV}, \, 
\epsilon_\eta-\mu=0.051~\mathrm{eV},&\\
&(n_{d_{z^2}} ,n_{p_y},n_\eta)=(0.55,1.32,0.13).&
\end{aligned}
\label{eq:dz2-charge}
\end{equation}
The relative weights of the local $f^2$ and $f^3$ configurations are given by $n_\Phi=|\Phi|^2$ and $n_\eta=\frac{1}{2N}\sum_{ils}\langle\eta^\dagger_{ils}\eta_{ils}\rangle$, respectively, where $N$ is the number of primitive cells. They are subject to the constraint $n_\Phi+n_\eta=1$. The average $f$-electron occupation per U site is thus given by $n_f=2+n_\eta=2.13$. 

To compute the $g$-factor, we now determine the ground state using a Gutzwiller variational ansatz~\cite{Gutzwiller1963PRL,Rice1985PRL} constructed from the many-body reference state $|\Omega\rangle$, wherein all U sites occupy the $f^2_{A_g}$ singlet and the conduction bands are empty. In momentum space, the variational wavefunction is
\begin{equation}
\begin{aligned}
|\Psi\rangle\sim{}&\mathcal{P} \prod_{(n,\vb{k})\in\mathrm{occ}}\Bigl[\sum_{l,s}\bigl(u^\eta_{nls\vb{k}}\eta^\dagger_{\vb{k}ls} +u^d_{nls\vb{k}}d^\dagger_{\vb{k}ls}\bigr)\\
&+\sum_{m,s}u^p_{nms,\vb{k}}p^\dagger_{\vb{k}ms}\Bigr]|\Omega\rangle,
\end{aligned}
\label{eq:variational-state}
\end{equation}
where the momentum-space operators are lattice Fourier transforms of the local operators, and $u^\eta_{nls,\vb{k}}$, $u^d_{nls,\vb{k}}$, and $u^p_{nms,\vb{k}}$ are their corresponding variational amplitudes. The product runs over all occupied bands $n$, inclusive of Kramers degeneracy. The Gutzwiller projector $\mathcal{P}$ excludes local double occupancy of the $\eta$ fermions. We focus on the dilute $f^3$ limit where the $\eta$-occupation is small, so the double occupancy in the unprojected product is suppressed. We therefore evaluate the energy and Zeeman response at zeroth order in the projection constraint, computing the amplitudes by diagonalizing the quadratic Bloch Hamiltonian, $H$.

\vspace{0.5em}
\noindent\textbf{Anisotropic and momentum-dependent $g$-factor} \par \noindent
\noindent
Using the full Hamiltonian Eq.~\eqref{eq:full-hamiltonian} with the parameters of Eq.~\eqref{eq:dz2-charge}, we compute the hybridized band structure $\epsilon_{n\vb{k}}$ and momentum-dependent quasiparticle $g$-factors.
\begin{figure}
    \centering
    \includegraphics[width=1.0\linewidth]{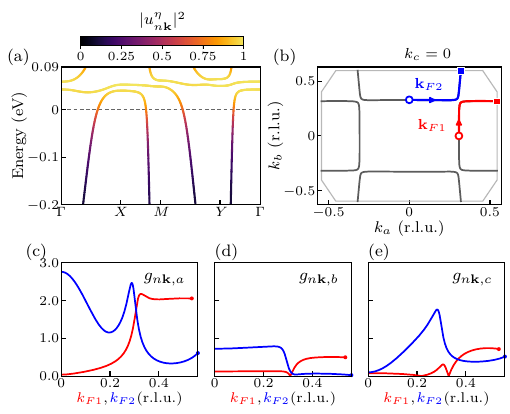}
    \caption{Momentum-dependent $g$-factor. (a) Hybridized band dispersion colored by the $\eta$-weight $\lvert u^\eta_{n\vb{k}}\rvert^2$, with the dashed line indicating the chemical potential. (b) Fermi surface in the $k_c=0$ plane. Arrows trace the progression along representative contours $\vb{k}_{F1}$ (red, originating at $k_b=0$) and $\vb{k}_{F2}$ (blue, originating at $k_a=0$) toward the Brillouin-zone boundary. (c)--(e) Evolution of the quasiparticle $g$-tensor components ($g_{n\vb{k},a}$, $g_{n\vb{k},b}$, $g_{n\vb{k},c}$) along these corresponding paths, plotted against the contour distance in reciprocal-lattice units.}
    \label{fig:g-momentum}
\end{figure}
The results are shown in Fig.~\ref{fig:g-momentum}. Figure~\ref{fig:g-momentum}(a) presents the mean-field effective band structure near the Fermi level, which displays substantial $\eta$-fermion weight at the Fermi surface and indicates strong hybridization effect. To illustrate the momentum dependence of the $g$-factor, we plot $g_{n\vb{k},a}$, $g_{n\vb{k},b}$, and $g_{n\vb{k},c}$ in Fig.~\ref{fig:g-momentum}(c)--(e), respectively, along the two Fermi-surface paths, $k_{F1}$ and $k_{F2}$, indicated in Fig.~\ref{fig:g-momentum}(b). Remarkably, the quasiparticle $g$-factor can reduce to zero at specific $\vb{k}$-points. 

This momentum dependence originates from the pseudospin dependence of the hybridization. On the Fermi surface at $k_b = k_c = 0$ ($k_{F1}=0$ in Fig.~\ref{fig:g-momentum}(c)--(e)), the $f$--$d$ hybridization is dominated by the $\sigma^x$ hopping term in Eq.~\eqref{eq:fd-projected-hopping}, which suppresses the magnetic response along all three axes: $g_b$ and $g_c$ are suppressed because $\sigma^x$ couples opposite pseudospins, while $g_{n\vb{k},a}$ is suppressed by the cancellation between the oppositely signed bare $g$-factors of the $f^3$ and conduction states. At $k_a = k_c = 0$ ($k_{F2}=0$ in Fig.~\ref{fig:g-momentum}(c)--(e)), the $\sigma^y$ term dominates the $f$--$p$ hybridization due to the bonding-like $\mathrm{Te}_2\,p_y$ combination, $p_\mathrm{A}^\dagger + p_\mathrm{B}^\dagger$, on the Fermi surface. Consequently, $g_{n\vb{k},c}$ is suppressed while $g_{n\vb{k},a}$ and $g_{n\vb{k},b}$ remain unsuppressed near that region. A detailed analysis of these momentum-dependent cancellations is provided in the SM.

To gain insight into how spin-dependent hybridization suppresses the magnetic response as shown above, we illustrate the underlying physics within a reduced basis. We Fourier transform $H$ and change to the $b$-quantized basis ($\sigma^y\ket{\pm_b}=\pm\ket{\pm_b}$). Because both $\sigma^x$ and $\sigma^z$ in Eq.~\eqref{eq:fd-projected-hopping} anticommute with $\sigma^y$, the $f$--$d$ hybridization only couples opposite $b$-polarizations. Retaining a single U sublattice channel and $t_{fd}^x$ term to illustrate the mechanism, the Fourier transform of Eq.~\eqref{eq:fd-projected-hopping} pairs $\eta^\dagger_{\vb{k},+_b}$ with $d_{\vb{k},-_b}$ via the matrix element $V_{\vb{k}}=2 i t_{fd}^x\sin(k_a a)$. In the reduced basis $(\eta_{\vb{k},+_b},d_{\vb{k},-_b})$, the Bloch Hamiltonian takes the $2\times 2$ form
\begin{equation}
H_{\mathrm{eff},\vb{k}}=
\begin{pmatrix}
\epsilon_{\eta}&V_{\vb{k}}\\
V^*_{\vb{k}}&\epsilon_{d,\vb{k}}
\end{pmatrix},
\label{eq:two-channel-H}
\end{equation}
where $\epsilon_{d,\vb{k}}$ is the bare $d$-band dispersion. The extension to the time-reversal symmetry partner basis is straightforward. Since the upper hybridized band lies above $\epsilon_\eta$, the Fermi surface belongs to the lower band with energy $E_{\vb{k}}=\frac{1}{2}(\epsilon_{\eta}+\epsilon_{d,\vb{k}})-\frac{1}{2}\sqrt{(\epsilon_{\eta}-\epsilon_{d,\vb{k}})^2+4|V_{\vb{k}}|^2}$ and quasiparticle creation operator
\begin{equation}
\gamma^\dagger_{\vb{k},+_b}=u_{\vb{k}}^\eta \eta^\dagger_{\vb{k},+_b}
+ u_{\vb{k}}^d d^\dagger_{\vb{k},-_b},
\label{eq:two-channel-operator}
\end{equation}
where $|u_{\vb{k}}^\eta|^2=\frac{1}{2}\bigl[1-(\epsilon_\eta-\epsilon_{d,\vb{k}})/\sqrt{(\epsilon_\eta-\epsilon_{d,\vb{k}})^2+4|V_{\vb{k}}|^2}\bigr]$ and $|u_{\vb{k}}^d|^2=1-|u_{\vb{k}}^\eta|^2$. 
The $b$-axis Zeeman Hamiltonian takes the form $H_Z^{(b)}=\frac{1}{2}\mu_B \mu_0 H \sum_{\vb{k}}(g_{\Gamma_{5u},b}\eta^\dagger_{\vb{k},+_b}\eta_{\vb{k},+_b}-g_d d^\dagger_{\vb{k},-_b}d_{\vb{k},-_b})$, where $g_d=2$ for the $d_{z^2}$ conduction electron, $\mu_B$ is the Bohr magneton, and $\mu_0 H$ denotes the external magnetic field. 
Because $\gamma^\dagger_{\vb{k},+_b}$ mixes states carrying opposite magnetic moments along $b$, projecting $H_Z^{(b)}$ onto the lower band yields a reduced effective $g$-factor,
\begin{equation}
\begin{aligned}
    g_{\vb{k},b}& =\bigl|g_{\Gamma_{5u},b} | u_{\vb{k}}^\eta |^2-g_d| u_{\vb{k}}^d |^2\bigr| \\ 
&=\left|\frac{g_{\Gamma_{5u},b} -g_d}{2}-\frac{g_{\Gamma_{5u},b} +g_d}{2}\frac{\epsilon_\eta-\epsilon_{d,\vb{k}}}{\sqrt{(\epsilon_\eta-\epsilon_{d,\vb{k}})^2+4|V_{\vb{k}}|^2}}\right|. \\ 
\end{aligned}
\label{eq:two-channel-g}
\end{equation}
The linear Zeeman splitting vanishes when $g_{\Gamma_{5u},b} | u_{\vb{k}}^\eta  |^2 = g_d| u_{\vb{k}}^d|^2$. 
This cancellation accounts for the vanishing effective $g$-factor at specific momentum points, as shown in Fig.~\ref{fig:g-momentum}(c)--(e). 

\vspace{0.5em}
\noindent\textbf{Intrinsic Zeeman type-II superconductivity} \par \noindent
A central consequence of the momentum-dependent $g$-factor is the emergence of intrinsic Zeeman type-II superconductivity, in which an applied magnetic field partially polarizes the Bogoliubov quasiparticles while maintaining a finite superconducting order parameter. In conventional isotropic superconductors, such a gapless polarized state, known as Sarma state, corresponds to a free-energy maximum and is thermodynamically unstable~\cite{Sarma1963JPCS}. Subsequent theoretical studies showed that the Sarma state can be stabilized in multiband systems with anisotropic superconducting gaps~\cite{Yang1998PRB,Barzykin2009PRB,He2009PRB}. Here, we demonstrate that an analogous state arises even for an isotropic, spatially uniform $s$-wave singlet gap. Because the partially spin-polarized SC state originates from the strong momentum-space anisotropy of $g_{n\vb{k}\nu}$, an intrinsic consequence of spin-orbit coupling, crystal-field splitting and hybridization, we term this phenomenon intrinsic Zeeman type-II superconductivity.

\begin{figure}
    \centering
    \includegraphics[width=1.0\linewidth]{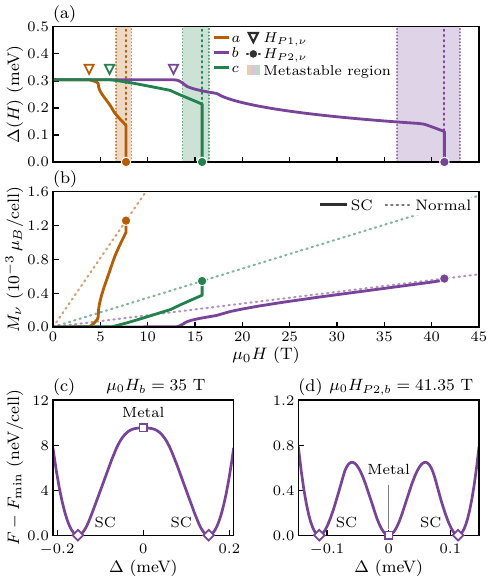}
    \caption{Self-consistent solution of a uniform $s$-wave singlet at $T=0$ for fields along $\nu=a,b,c$. (a) The gap remains at $\Delta_0=0.304\mathrm{meV}$ up to the polarization onset at $\mu_0 H_{P1,\nu}=(3.81, 12.72, 5.97)\mathrm{T}$ (open triangles). The first order phase transition into metal state happens at $\mu_0H_{P2,\nu}=(7.71, 41.35, 15.75)$~T. Each shaded interval spans the fields where the metal and the superconducting state are both local free-energy minima. (b) Quasiparticle magnetization in the superconducting (solid) and normal (dotted) states. (c,d) Free energy per primitive cell relative to the metal at $\mu_0 H_b=35$ and $41.35$~T, respectively. The metal state at $|\Delta|=0$ changes from a local maximum to a local minimum. At the first-order transition point, $H_{P2}$, the metal and superconducting state have the same energy. }
    \label{fig:s-wave-gap}
\end{figure}

To illustrate this mechanism, we neglect orbital and vortex effects and apply weak-coupling Bardeen--Cooper--Schrieffer (BCS) theory to $s$-wave singlet pairing between opposite-momentum states $(n,\vb{k},+)$ and $(n,-\vb{k},-)$ with a uniform order parameter $\Delta(H)$. For a field $\mu_0H$ along axis $\nu=a,b,c$, the Zeeman splitting varies across the Fermi surface according to $g_{n\vb{k}\nu}$ in Fig.~\ref{fig:g-momentum}. The normal state dispersion is $\epsilon_{n\vb{k}}$ and the Bogoliubov energy dispersion is $\mathcal E_{n\vb{k}}=\sqrt{\epsilon_{n\vb{k}}^2+\Delta(H)^2}$. 
For a pairing attraction $V_0>0$ with a cutoff energy $E_c\gg k_B T_c$, the BCS gap equation has the form,
\begin{equation}
\begin{aligned}
1=\frac{V_0}{N}
\sum_{\substack{n,\vb{k}\\|\epsilon_{n\vb{k}}|<E_c}}\frac{1}{2\mathcal{E}_{n\vb{k}}} &[1-f_T\left(
\mathcal E_{n\vb{k}}
-\tfrac12\mu_B g_{n\vb{k}\nu}\mu_0H
\right)\\
&\quad-f_T\!\left(
\mathcal E_{n\vb{k}}
+\tfrac12\mu_B g_{n\vb{k}\nu}\mu_0H
\right)], \\ 
\end{aligned}
\label{eq:isotropic-zero-T-sum}
\end{equation}
where $f_T$ is the Fermi-Dirac function with temperature $T$, $N$ is the number of unit cell, and $\mu_0$ is the vacuum permeability and $\nu = a,b,c$. 
Using $T_c=2$~K gives a zero-field gap of $\Delta(0)=0.304\,\mathrm{meV}$. At zero temperature, the gap function satisfies
\begin{equation}
    \begin{aligned}
&\ln\frac{\Delta(0)}{\Delta(H)}
 =\sum_{n,\vb{k}}\frac{\delta(\epsilon_{n\vb{k}})}{N\mathcal N(\mu)}
\label{eq:isotropic-gap-field}\\
&\quad{}\times\Theta\!\left(\tfrac12\mu_B g_{n\vb{k}\nu}\mu_0H-\Delta(H)\right)
 \operatorname{arcosh}\!\frac{\mu_B g_{n\vb{k}\nu}\mu_0H}{2\Delta(H)} ,
\end{aligned}
\end{equation}
where $\mathcal{N}(\mu)$ denotes the density of states at the Fermi-surface. 
Each occupied lower-branch quasiparticle carries a magnetic moment $\mu_B g_{n\vb{k}\nu}/2$. Summing over these states gives the pseudo-spin magnetization per primitive cell,
\begin{equation}
M_{\mathrm{SC},\nu}(H)=\frac{\mu_B}{2N}\sum_{n,\vb{k}}g_{n\vb{k}\nu}\,
 f_0\!\left(\mathcal E_{n\vb{k}}-\tfrac12\mu_B g_{n\vb{k}\nu}\mu_0H\right).
\label{eq:isotropic-spin-magnetization}
\end{equation}

Comparing the self-consistent BCS solution with the conventional Clogston estimate reflects how momentum-dependent $g$ factors enhance the upper critical field. In the conventional Pauli limit~\cite{Clogston1962PRL,Chandrasekhar1962APL}, averaging over the Fermi-surface gives $(g_a,g_b,g_c)=(1.295,0.377,0.596)$.
Equating the zero-field condensation energy to the normal-state polarization energy yields $\mu_0 H_{P,\nu}  = \tfrac{\sqrt{2}\Delta(0)}{g_\nu \mu_B }=(5.73, 19.69, 12.47)$~T along $(a,b,c)$ (See SM for detail). Incorporating the full momentum dependence of $g_{n\vb{k}\nu}$, however, splits this single transition into two characteristic fields, as depicted in Fig.~\ref{fig:s-wave-gap} (a,b). Below the lower threshold $H_{P1,\nu}$, the Zeeman splitting remains smaller than $\Delta(0)$ on every momentum point, so $M_{\mathrm{SC},\nu}(H)=0$ and $\Delta(H)=\Delta(0)$. Above $H_{P1,\nu}$, the Zeeman shift exceeds $\Delta(H)$ at momenta with the largest $g_{n\vb{k}\nu}$, populating quasiparticle states that generate a finite magnetization $M_{\mathrm{SC},\nu}(H)$ as shown in Fig. \ref{fig:s-wave-gap} (b). Meanwhile, the factor $1-f_T$ in Eq.~\eqref{eq:isotropic-zero-T-sum} removes these polarized states from the pairing sum, suppressing $\Delta(H)$ while small $g$-factor regions remain gapped. This partial polarization lowers the superconducting free energy and requires a substantially larger field to drive the transition into the normal metal. 
For the BCS solution, we obtain $\mu_0H_{P1,\nu}=(3.81, 12.72, 5.97)$~T and $\mu_0H_{P2,\nu}=(7.71, 41.35, 15.75)$~T. Just below $H_{P2,b}$, the paired state nearly recovers the full normal-state spin magnetization while a substantial fraction of the Fermi surface remains gapped.

Near the upper critical field $H_{P2}$, there is a metastable coexistence region where local free-energy minima for both the normal and superconducting states appear. Along $b$, these two minima coexist from $36.35$~T to $43.01$~T and matches at the first-order transition $\mu_0H_{P2,b}=41.35$~T, as depicted in Fig.~\ref{fig:s-wave-gap} (d).  For comparison, the free energy at the field below the meta-stable region is shown in Fig. ~\ref{fig:s-wave-gap} (c). While this metastable coexistence region provides a potential setting for finite-momentum Fulde--Ferrell--Larkin--Ovchinnikov (FFLO) pairing~\cite{Fulde1964PR,Larkin1965JETP}, exploring such finite-$\vb{q}$ states is beyond the scope of this work.

Recent $^{125}$Te NMR measurements provide experimental evidence for this field-induced quasiparticle polarization along the $b$ axis~\cite{Matsumura2026PRB}. By modeling the vortex contribution within Ginzburg--Landau theory to isolate the intrinsic spin Knight shift, their study observes a increasing pseudospin-induced NMR Knight shift above $\mu_0H_b\approx 5$~T and approaching the normal-state value near $15$~T. While our calculation yields higher critical fields, the field dependence of $M(H)$ agrees qualitatively with the experimental behavior.

\vspace{0.5em}
\noindent\textbf{\large Discussion} \par \noindent
We have developed a microscopic theory of $\mathrm{UTe}_2$ by combining a DFT-guided tight-binding model of itinerant $\mathrm{U}\,d_{z^2}$ and $\mathrm{Te}_2\,p_y$ orbitals with local $\mathrm{U}\,5f^2$ and $5f^3$ many-body states under a $D_{2h}$ crystal field. Spin-dependent hybridization between these local and itinerant sectors generates a strongly anisotropic, momentum-dependent quasiparticle $g$-factor, which is suppressed along the $b$ axis through magnetic-moment cancellation between different orbital components. Solving the self-consistent BCS gap equation in a Zeeman field demonstrates that this momentum dependence stabilizes partial quasiparticle polarization alongside a finite superconducting order parameter. This intrinsic Zeeman type-II superconductivity enhances the $b$-axis Pauli-limiting field beyond $40\,\mathrm{T}$ even for a uniform $s$-wave singlet.

Several simplifying assumptions in our effective model merit further discussion and extensions. First, we restrict the local Hilbert space to the lowest crystal field levels, namely the $f^2_{A_g}$ singlet and the $f^3_{\Gamma_{5u}}$ Kramers doublet, neglecting higher crystal field multiplets. Because the metamagnetic transition in $\mathrm{UTe}_2$ occurs at $35\,\mathrm{T}$ along the $b$ axis~\cite{Miyake2019JPSJ,Knebel2019JPSJ,Ran2019NatPhys}, which lies slightly above the ambient pressure superconducting critical field, excited crystal field states are expected to play a secondary role in the intermediate field superconducting regime. Incorporating additional crystal field multiplets into the periodic Anderson model will be essential for capturing metamagnetism and reentrant superconductivity in future work. Second, while our tight binding Hamiltonian retains the dominant $\mathrm{U}\,d_{z^2}$ and $\mathrm{Te}_2\,p_y$ orbitals identified by DFT, additional $\mathrm{U}\,d$ or $\mathrm{Te}\,p$ orbitals may also contribute minor weight near the Fermi level. Nevertheless, because the strong suppression of $g_b$ is governed by $D_{2h}$ symmetry and the dominant itinerant orbital, our conclusions remain qualitatively robust against additional orbital contributions.

Overall, our framework provides a promising microscopic foundation for understanding the interplay of local-moment correlations, spin-orbit coupling, and superconductivity in $\mathrm{UTe}_2$. More broadly, these results call for a reassessment of superconducting pairing symmetries inferred  from upper critical fields and Knight-shift measurements. 
Future investigations extending this momentum-dependent $g$-factor formalism to unconventional odd-parity or mixed-parity pairing channels, finite-momentum FFLO states within the metastable coexistence regime, and the full temperature--magnetic-field phase diagram will further clarify the superconducting state of $\mathrm{UTe}_2$.

\vspace{0.5em}
\noindent\textbf{\large Methods} \par  
\vspace{0.5em}
\noindent\textbf{Density Functional theory calculations}\par\noindent 
To determine the microscopic parameters of our model, we performed density functional theory (DFT) calculations using Quantum ESPRESSO~\cite{Giannozzi2009JPCM} with spin--orbit coupling included. First, to obtain the bare single-electron $\mathrm{U}\,5f$--$\mathrm{Te}_2\,5p$ and $\mathrm{U}\,5f$--$\mathrm{U}\,6d$ hopping amplitudes, we carried out a calculation using an on-site Hubbard interaction $U = 2\,\mathrm{eV}$ on the $\mathrm{U}\,5f$ shell. Extracting the spin-independent hopping matrices in a localized orbital basis, we projected each atomic $f$-electron creation operator onto the charge-fluctuation fermion. Second, to establish the baseline conduction-band structure and fillings prior to $f$-electron hybridization, we performed a separate open-core calculation within the local-density approximation with $f^2$ configuration frozen in the core. Consistent with previous electronic-structure studies~\cite{Christovam2024PRR,Theuss2024NatPhys}, the Fermi-level states are dominated by the $\mathrm{U}\,6d_{z^2}$ and $\mathrm{Te}_2\,5p_y$ orbitals. Integrating their projected densities of states up to the Fermi energy yields $0.696$ electrons per $\mathrm{U}$ atom and $1.347$ electrons per $\mathrm{Te}_2$ site. In our tight-binding model, we round the $\mathrm{Te}_2$ filling to $n_{p_y} = 1.35$ per Te$_2$ site and enforce charge neutrality, setting the baseline $\mathrm{U}\,6d_{z^2}$ filling to $n_{d_{z^2}} = 0.65$ per U site.

\vspace{0.5em}
\noindent\textbf{Data availability}\par
\noindent
The model parameters and numerical data underlying Figs.~1--3 are available on Zenodo at [URL]. 

\vspace{0.5em}
\noindent\textbf{Code availability}\par
\noindent
The code used in this study is available on Zenodo at [URL].

\bibliographystyle{naturemag}
\bibliography{cites}

@article{Scheie2021JAC,
  author  = {Scheie, Allen},
  title   = {{PyCrystalField}: software for calculation, analysis and fitting of crystal electric field Hamiltonians},
  journal = {Journal of Applied Crystallography},
  volume  = {54},
  number  = {1},
  pages   = {356--362},
  year    = {2021},
  doi     = {10.1107/S160057672001554X},
  url     = {https://doi.org/10.1107/S160057672001554X}
}

@article{Ran2019Science,
  author = {Ran, Sheng and Eckberg, Chris and Ding, Qing-Ping and Furukawa, Yuji and Metz, Tristin and Saha, Shanta R. and Liu, I-Lin and Zic, Mark and Kim, Hyunsoo and Paglione, Johnpierre and Butch, Nicholas P.},
  title = {Nearly ferromagnetic spin-triplet superconductivity},
  journal = {Science},
  volume = {365},
  pages = {684--687},
  year = {2019},
  doi = {10.1126/science.aav8645},
  url = {https://doi.org/10.1126/science.aav8645},
}

@article{Miyake2019JPSJ,
  author = {Miyake, Atsushi and Shimizu, Yusei and Sato, Yoshiki J. and Li, DeXin and Nakamura, Ai and Homma, Yoshiya and Honda, Fuminori and Flouquet, Jacques and Tokunaga, Masashi and Aoki, Dai},
  title = {Metamagnetic Transition in Heavy Fermion Superconductor {UTe2}},
  journal = {Journal of the Physical Society of Japan},
  volume = {88},
  pages = {063706},
  year = {2019},
  doi = {10.7566/JPSJ.88.063706},
  url = {https://doi.org/10.7566/JPSJ.88.063706}
}

@article{Li2021JPSJ,
  author = {Li, Dexin and Nakamura, Ai and Honda, Fuminori and Sato, Yoshiki J. and Homma, Yoshiya and Shimizu, Yusei and Ishizuka, Jun and Yanase, Youichi and Knebel, Georg and Flouquet, Jacques and Aoki, Dai},
  title = {Magnetic Properties under Pressure in Novel Spin-Triplet Superconductor {UTe2}},
  journal = {Journal of the Physical Society of Japan},
  volume = {90},
  pages = {073703},
  year = {2021},
  doi = {10.7566/JPSJ.90.073703},
  url = {https://doi.org/10.7566/JPSJ.90.073703}
}

@article{Willa2021PRB,
  author = {Willa, Kristin and Hardy, Fr{\'e}d{\'e}ric and Aoki, Dai and Li, Dexin and Wiecki, Paul and Lapertot, G{\'e}rard and Meingast, Christoph},
  title = {Thermodynamic signatures of short-range magnetic correlations in {UTe2}},
  journal = {Physical Review B},
  volume = {104},
  pages = {205107},
  year = {2021},
  doi = {10.1103/PhysRevB.104.205107},
  url = {https://doi.org/10.1103/PhysRevB.104.205107}
}

@article{Aoki2019JPSJ,
  author = {Aoki, Dai and Nakamura, Ai and Honda, Fuminori and Li, Dexin and Homma, Yoshiya and Shimizu, Yusei and Sato, Yoshiki J. and Knebel, Georg and Brison, Jean-Pascal and Pourret, Alexandre and Braithwaite, Daniel and Lapertot, G{\'e}rard and Niu, Qun and Vali{\v s}ka, Michal and Harima, Hisatomo and Flouquet, Jacques},
  title = {Unconventional Superconductivity in Heavy Fermion {UTe$_2$}},
  journal = {J. Phys. Soc. Jpn.},
  volume = {88},
  pages = {043702},
  year = {2019},
  doi = {10.7566/JPSJ.88.043702},
  url = {https://doi.org/10.7566/JPSJ.88.043702},
}

@article{Knebel2019JPSJ,
  author = {Knebel, Georg and Knafo, William and Pourret, Alexandre and Niu, Qun and Vali{\v s}ka, Michal and Braithwaite, Daniel and Lapertot, G{\'e}rard and Nardone, Marc and Zitouni, Abdelaziz and Mishra, Sanu and Sheikin, Ilya and Seyfarth, Gabriel and Brison, Jean-Pascal and Aoki, Dai and Flouquet, Jacques},
  title = {Field-Reentrant Superconductivity Close to a Metamagnetic Transition in the Heavy-Fermion Superconductor {UTe$_2$}},
  journal = {J. Phys. Soc. Jpn.},
  volume = {88},
  pages = {063707},
  year = {2019},
  doi = {10.7566/JPSJ.88.063707},
  url = {https://doi.org/10.7566/JPSJ.88.063707},
}

@article{Ivanov2001PRL,
  author = {Ivanov, D. A.},
  title = {Non-{Abelian} Statistics of Half-Quantum Vortices in {$p$}-Wave Superconductors},
  journal = {Phys. Rev. Lett.},
  volume = {86},
  pages = {268--271},
  year = {2001},
  doi = {10.1103/PhysRevLett.86.268},
  url = {https://doi.org/10.1103/PhysRevLett.86.268},
}

@article{DasSarma2006PRB,
  author = {Das Sarma, Sankar and Nayak, Chetan and Tewari, Sumanta},
  title = {Proposal to stabilize and detect half-quantum vortices in strontium ruthenate thin films: Non-{Abelian} braiding statistics of vortices in a {$p_x+i p_y$} superconductor},
  journal = {Phys. Rev. B},
  volume = {73},
  pages = {220502},
  year = {2006},
  doi = {10.1103/PhysRevB.73.220502},
  url = {https://doi.org/10.1103/PhysRevB.73.220502},
}

@article{Read2000PRB,
  author = {Read, N. and Green, Dmitry},
  title = {{Paired states of fermions in two dimensions with breaking of parity and time-reversal symmetries and the fractional quantum Hall effect}},
  journal = {Phys. Rev. B},
  volume = {61}, pages = {10267--10297}, year = {2000},
  doi = {10.1103/physrevb.61.10267}, url = {https://doi.org/10.1103/physrevb.61.10267},
}

@article{Stern2004PRB,
  author = {Stern, Ady and von Oppen, Felix and Mariani, Eros},
  title = {{Geometric phases and quantum entanglement as building blocks for non-Abelian quasiparticle statistics}},
  journal = {Phys. Rev. B},
  volume = {70}, pages = {205338}, year = {2004},
  doi = {10.1103/physrevb.70.205338}, url = {https://doi.org/10.1103/physrevb.70.205338},
}

@article{Stone2006PRB,
  author = {Stone, Michael and Chung, Suk-Bum},
  title = {{Fusion rules and vortices in $p_x+i p_y$ superconductors}},
  journal = {Phys. Rev. B},
  volume = {73}, pages = {014505}, year = {2006},
  doi = {10.1103/physrevb.73.014505}, url = {https://doi.org/10.1103/physrevb.73.014505},
}

@article{Tewari2007PRL,
  author = {Tewari, Sumanta and Das Sarma, S. and Nayak, Chetan and Zhang, Chuanwei and Zoller, P.},
  title = {{Quantum Computation using Vortices and Majorana Zero Modes of a $p_x+i p_y$ Superfluid of Fermionic Cold Atoms}},
  journal = {Phys. Rev. Lett.},
  volume = {98}, pages = {010506}, year = {2007},
  doi = {10.1103/physrevlett.98.010506}, url = {https://doi.org/10.1103/physrevlett.98.010506},
}

@article{Kitaev2003AnnPhys,
  author = {Kitaev, A.Yu.},
  title = {{Fault-tolerant quantum computation by anyons}},
  journal = {Ann. Phys.},
  volume = {303}, pages = {2--30}, year = {2003},
  doi = {10.1016/s0003-4916(02)00018-0}, url = {https://doi.org/10.1016/s0003-4916(02)00018-0},
}

@article{Nayak2008RMP,
  author = {Nayak, Chetan and Simon, Steven H. and Stern, Ady and Freedman, Michael and Das Sarma, Sankar},
  title = {{Non-Abelian anyons and topological quantum computation}},
  journal = {Rev. Mod. Phys.},
  volume = {80}, pages = {1083--1159}, year = {2008},
  doi = {10.1103/revmodphys.80.1083}, url = {https://doi.org/10.1103/revmodphys.80.1083},
}

@article{Alicea2012RPP,
  author = {Alicea, Jason},
  title = {{New directions in the pursuit of Majorana fermions in solid state systems}},
  journal = {Rep. Prog. Phys.},
  volume = {75}, pages = {076501}, year = {2012},
  doi = {10.1088/0034-4885/75/7/076501}, url = {https://doi.org/10.1088/0034-4885/75/7/076501},
}

@article{Sato2017RPP,
  author = {Sato, Masatoshi and Ando, Yoichi},
  title = {{Topological superconductors: a review}},
  journal = {Rep. Prog. Phys.},
  volume = {80}, pages = {076501}, year = {2017},
  doi = {10.1088/1361-6633/aa6ac7}, url = {https://doi.org/10.1088/1361-6633/aa6ac7},
}

@article{Kallin2016RPP,
  author = {Kallin, Catherine and Berlinsky, John},
  title = {{Chiral superconductors}},
  journal = {Rep. Prog. Phys.},
  volume = {79}, pages = {054502}, year = {2016},
  doi = {10.1088/0034-4885/79/5/054502}, url = {https://doi.org/10.1088/0034-4885/79/5/054502},
}

@article{Jang2011Science,
  author = {Jang, J. and Ferguson, D. G. and Vakaryuk, V. and Budakian, R. and Chung, S. B. and Goldbart, P. M. and Maeno, Y.},
  title = {{Observation of Half-Height Magnetization Steps in Sr$_2$RuO$_4$}},
  journal = {Science},
  volume = {331}, pages = {186--188}, year = {2011},
  doi = {10.1126/science.1193839}, url = {https://doi.org/10.1126/science.1193839},
}

@article{Pustogow2019Nature,
  author = {Pustogow, A. and Luo, Yongkang and Chronister, A. and Su, Y.-S. and Sokolov, D. A. and Jerzembeck, F. and Mackenzie, A. P. and Hicks, C. W. and Kikugawa, N. and Raghu, S. and Bauer, E. D. and Brown, S. E.},
  title = {{Constraints on the superconducting order parameter in Sr$_2$RuO$_4$ from oxygen-17 nuclear magnetic resonance}},
  journal = {Nature},
  volume = {574}, pages = {72--75}, year = {2019},
  doi = {10.1038/s41586-019-1596-2}, url = {https://doi.org/10.1038/s41586-019-1596-2},
}

@article{Maeno2024NatPhys,
  author = {Maeno, Y. and Ikeda, A. and Mattoni, G.},
  title = {{Thirty years of puzzling superconductivity in Sr$_2$RuO$_4$}},
  journal = {Nat. Phys.},
  volume = {20}, pages = {1712--1718}, year = {2024},
  doi = {10.1038/s41567-024-02656-0}, url = {https://doi.org/10.1038/s41567-024-02656-0},
}

@article{Hayes2021Science,
  author = {Hayes, I. M. and Wei, D. S. and Metz, T. and Zhang, J. and Eo, Y. S. and Ran, S. and Saha, S. R. and Collini, J. and Butch, N. P. and Agterberg, D. F. and Kapitulnik, A. and Paglione, J.},
  title = {{Multicomponent superconducting order parameter in UTe$_2$}},
  journal = {Science},
  volume = {373}, pages = {797--801}, year = {2021},
  doi = {10.1126/science.abb0272}, url = {https://doi.org/10.1126/science.abb0272},
}

@article{Ajeesh2023PRX,
  author = {Ajeesh, M. O. and Bordelon, M. and Girod, C. and Mishra, S. and Ronning, F. and Bauer, E. D. and Maiorov, B. and Thompson, J. D. and Rosa, P. F. S. and Thomas, S. M.},
  title = {{Fate of Time-Reversal Symmetry Breaking in UTe$_2$}},
  journal = {Phys. Rev. X},
  volume = {13}, pages = {041019}, year = {2023},
  doi = {10.1103/physrevx.13.041019}, url = {https://doi.org/10.1103/physrevx.13.041019},
}

@article{Theuss2024NatPhys,
  author = {Theuss, Florian and Shragai, Avi and Grissonnanche, Gaël and Hayes, Ian M. and Saha, Shanta R. and Eo, Yun Suk and Suarez, Alonso and Shishidou, Tatsuya and Butch, Nicholas P. and Paglione, Johnpierre and Ramshaw, B. J.},
  title = {{Single-component superconductivity in UTe$_2$ at ambient pressure}},
  journal = {Nat. Phys.},
  volume = {20}, pages = {1124--1130}, year = {2024},
  doi = {10.1038/s41567-024-02493-1}, url = {https://doi.org/10.1038/s41567-024-02493-1},
}

@article{Jiao2020Nature,
  author = {Jiao, Lin and Howard, Sean and Ran, Sheng and Wang, Zhenyu and Rodriguez, Jorge Olivares and Sigrist, Manfred and Wang, Ziqiang and Butch, Nicholas P. and Madhavan, Vidya},
  title = {{Chiral superconductivity in heavy-fermion metal UTe$_2$}},
  journal = {Nature},
  volume = {579}, pages = {523--527}, year = {2020},
  doi = {10.1038/s41586-020-2122-2}, url = {https://doi.org/10.1038/s41586-020-2122-2},
}

@article{Wang2025NatPhys,
  author = {Wang, Shuqiu and Zhussupbekov, Kuanysh and Carroll, Joseph P. and Hu, Bin and Liu, Xiaolong and Pangburn, Emile and Crepieux, Adeline and Pepin, Catherine and Broyles, Christopher and Ran, Sheng and Butch, Nicholas P. and Saha, Shanta and Paglione, Johnpierre and Bena, Cristina and Davis, J. C. Séamus and Gu, Qiangqiang},
  title = {{Odd-parity quasiparticle interference in the superconductive surface state of UTe$_2$}},
  journal = {Nat. Phys.},
  volume = {21}, pages = {1555--1562}, year = {2025},
  doi = {10.1038/s41567-025-03000-w}, url = {https://doi.org/10.1038/s41567-025-03000-w},
}

@article{Volovik1999JETPLett,
  author = {Volovik, G. E.},
  title = {{Fermion zero modes on vortices in chiral superconductors}},
  journal = {JETP Lett.}, volume = {70}, pages = {609--614}, year = {1999},
  doi = {10.1134/1.568223}, url = {https://doi.org/10.1134/1.568223}
}

@article{Gurarie2007PRB,
  author = {Gurarie, V. and Radzihovsky, L.},
  title = {{Zero modes of two-dimensional chiral $p$-wave superconductors}},
  journal = {Phys. Rev. B}, volume = {75}, pages = {212509}, year = {2007},
  doi = {10.1103/PhysRevB.75.212509}, url = {https://doi.org/10.1103/PhysRevB.75.212509}
}

@article{Chung2007PRL,
  author = {Chung, S. B. and Bluhm, H. and Kim, E.-A.},
  title = {{Stability of Half-Quantum Vortices in $p_x+i p_y$ Superconductors}},
  journal = {Phys. Rev. Lett.}, volume = {99}, pages = {197002}, year = {2007},
  doi = {10.1103/PhysRevLett.99.197002}, url = {https://doi.org/10.1103/PhysRevLett.99.197002}
}

@article{Cheng2009PRL,
  author = {Cheng, M. and Lutchyn, R. M. and Galitski, V. and Das Sarma, S.},
  title = {{Splitting of Majorana-Fermion Modes due to Intervortex Tunneling in a $p_x+i p_y$ Superconductor}},
  journal = {Phys. Rev. Lett.}, volume = {103}, pages = {107001}, year = {2009},
  doi = {10.1103/PhysRevLett.103.107001}, url = {https://doi.org/10.1103/PhysRevLett.103.107001}
}

@article{Vakaryuk2009PRL,
  author = {Vakaryuk, V. and Leggett, A. J.},
  title = {{Spin Polarization of Half-Quantum Vortex in Systems with Equal Spin Pairing}},
  journal = {Phys. Rev. Lett.}, volume = {103}, pages = {057003}, year = {2009},
  doi = {10.1103/PhysRevLett.103.057003}, url = {https://doi.org/10.1103/PhysRevLett.103.057003}
}

@article{Grosfeld2011PRB,
  author = {Grosfeld, E. and Seradjeh, B. and Vishveshwara, S.},
  title = {{Proposed Aharonov-Casher interference measurement of non-Abelian vortices in chiral $p$-wave superconductors}},
  journal = {Phys. Rev. B}, volume = {83}, pages = {104513}, year = {2011},
  doi = {10.1103/PhysRevB.83.104513}, url = {https://doi.org/10.1103/PhysRevB.83.104513}
}

@article{Rice1995JPCM,
  author = {Rice, T. M. and Sigrist, M.},
  title = {{Sr$_2$RuO$_4$: an electronic analogue of $^3$He?}},
  journal = {J. Phys.: Condens. Matter}, volume = {7}, pages = {L643--L648}, year = {1995},
  doi = {10.1088/0953-8984/7/47/002}, url = {https://doi.org/10.1088/0953-8984/7/47/002}
}

@article{Mackenzie2003RMP,
  author = {Mackenzie, A. P. and Maeno, Y.},
  title = {{The superconductivity of Sr$_2$RuO$_4$ and the physics of spin-triplet pairing}},
  journal = {Rev. Mod. Phys.}, volume = {75}, pages = {657--712}, year = {2003},
  doi = {10.1103/RevModPhys.75.657}, url = {https://doi.org/10.1103/RevModPhys.75.657}
}

@article{Luke1998Nature,
  author = {Luke, G. M. and Fudamoto, Y. and Kojima, K. M. and Larkin, M. I. and Merrin, J. and Nachumi, B. and Uemura, Y. J. and Maeno, Y. and Mao, Z. Q. and Mori, Y. and Nakamura, H. and Sigrist, M.},
  title = {{Time-reversal symmetry-breaking superconductivity in Sr$_2$RuO$_4$}},
  journal = {Nature}, volume = {394}, pages = {558--561}, year = {1998},
  doi = {10.1038/29038}, url = {https://doi.org/10.1038/29038}
}

@article{Xia2006PRL,
  author = {Xia, J. and Maeno, Y. and Beyersdorf, P. T. and Fejer, M. M. and Kapitulnik, A.},
  title = {{High Resolution Polar Kerr Effect Measurements of Sr$_2$RuO$_4$: Evidence for Broken Time-Reversal Symmetry in the Superconducting State}},
  journal = {Phys. Rev. Lett.}, volume = {97}, pages = {167002}, year = {2006},
  doi = {10.1103/PhysRevLett.97.167002}, url = {https://doi.org/10.1103/PhysRevLett.97.167002}
}

@article{Maeno2012JPSJ,
  author = {Maeno, Y. and Kittaka, S. and Nomura, T. and Yonezawa, S. and Ishida, K.},
  title = {{Evaluation of Spin-Triplet Superconductivity in Sr$_2$RuO$_4$}},
  journal = {J. Phys. Soc. Jpn.}, volume = {81}, pages = {011009}, year = {2012},
  doi = {10.1143/JPSJ.81.011009}, url = {https://doi.org/10.1143/JPSJ.81.011009}
}

@article{Kallin2012RPP,
  author = {Kallin, C.},
  title = {{Chiral $p$-wave order in Sr$_2$RuO$_4$}},
  journal = {Rep. Prog. Phys.}, volume = {75}, pages = {042501}, year = {2012},
  doi = {10.1088/0034-4885/75/4/042501}, url = {https://doi.org/10.1088/0034-4885/75/4/042501}
}

@article{Mackenzie2017npjQM,
  author = {Mackenzie, A. P. and Scaffidi, T. and Hicks, C. W. and Maeno, Y.},
  title = {{Even odder after twenty-three years: the superconducting order parameter puzzle of Sr$_2$RuO$_4$}},
  journal = {npj Quantum Mater.}, volume = {2}, pages = {40}, year = {2017},
  doi = {10.1038/s41535-017-0045-4}, url = {https://doi.org/10.1038/s41535-017-0045-4}
}

@article{Yasui2017PRB,
  author = {Yasui, Y. and Lahabi, K. and Anwar, M. S. and Nakamura, Y. and Yonezawa, S. and Terashima, T. and Aarts, J. and Maeno, Y.},
  title = {{Little-Parks oscillations with half-quantum fluxoid features in Sr$_2$RuO$_4$ microrings}},
  journal = {Phys. Rev. B}, volume = {96}, pages = {180507}, year = {2017},
  doi = {10.1103/PhysRevB.96.180507}, url = {https://doi.org/10.1103/PhysRevB.96.180507}
}

@article{Chronister2021PNAS,
  author = {Chronister, A. and Pustogow, A. and Kikugawa, N. and Sokolov, D. A. and Jerzembeck, F. and Hicks, C. W. and Mackenzie, A. P. and Bauer, E. D. and Brown, S. E.},
  title = {{Evidence for even parity unconventional superconductivity in Sr$_2$RuO$_4$}},
  journal = {Proc. Natl. Acad. Sci. U.S.A.}, volume = {118}, pages = {e2025313118}, year = {2021},
  doi = {10.1073/pnas.2025313118}, url = {https://doi.org/10.1073/pnas.2025313118}
}

@article{Cai2022PRB,
  author = {Cai, X. and Zakrzewski, B. M. and Ying, Y. A. and Kee, H.-Y. and Sigrist, M. and Ortmann, J. E. and Sun, W. and Mao, Z. and Liu, Y.},
  title = {{Magnetoresistance oscillation study of the spin counterflow half-quantum vortex in doubly connected mesoscopic superconducting cylinders of Sr$_2$RuO$_4$}},
  journal = {Phys. Rev. B}, volume = {105}, pages = {224510}, year = {2022},
  doi = {10.1103/PhysRevB.105.224510}, url = {https://doi.org/10.1103/PhysRevB.105.224510}
}

@article{Mattoni2026NatCommun,
  author = {Mattoni, G. and Johnson, T. and Ikeda, A. and Paul, S. and Bobowski, J. and Sigrist, M. and Maeno, Y.},
  title = {{Direct evidence for the absence of coupling between shear strain and superconductivity in Sr$_2$RuO$_4$}},
  journal = {Nat. Commun.}, volume = {17}, pages = {700}, year = {2026},
  doi = {10.1038/s41467-025-67307-1}, url = {https://doi.org/10.1038/s41467-025-67307-1}
}

@article{Aoki2022JPCM,
  author = {Aoki, D. and Brison, J.-P. and Flouquet, J. and Ishida, K. and Knebel, G. and Tokunaga, Y. and Yanase, Y.},
  title = {{Unconventional superconductivity in UTe$_2$}},
  journal = {J. Phys.: Condens. Matter}, volume = {34}, pages = {243002}, year = {2022},
  doi = {10.1088/1361-648X/ac5863}, url = {https://doi.org/10.1088/1361-648X/ac5863}
}

@article{Fulde1964PR,
  author = {Fulde, Peter and Ferrell, Richard A.},
  title = {Superconductivity in a Strong Spin-Exchange Field},
  journal = {Physical Review},
  volume = {135},
  number = {3A},
  pages = {A550--A563},
  year = {1964},
  doi = {10.1103/PhysRev.135.A550},
  url = {https://doi.org/10.1103/PhysRev.135.A550}
}

@article{Larkin1965JETP,
  author = {Larkin, A. I. and Ovchinnikov, Yu. N.},
  title = {Nonuniform State of Superconductors},
  journal = {Soviet Physics JETP},
  volume = {20},
  number = {3},
  pages = {762--769},
  year = {1965},
  url = {https://inspirehep.net/literature/47905}
}

@article{Sarma1963JPCS,
  author = {Sarma, G.},
  title = {On the influence of a uniform exchange field acting on the spins of the conduction electrons in a superconductor},
  journal = {Journal of Physics and Chemistry of Solids},
  volume = {24},
  number = {8},
  pages = {1029--1032},
  year = {1963},
  doi = {10.1016/0022-3697(63)90007-6},
  url = {https://doi.org/10.1016/0022-3697(63)90007-6}
}

@article{Barzykin2009PRB,
  author = {Barzykin, Victor},
  title = {Magnetic-field-induced gapless state in multiband superconductors},
  journal = {Physical Review B},
  volume = {79},
  pages = {134517},
  year = {2009},
  doi = {10.1103/PhysRevB.79.134517},
  url = {https://doi.org/10.1103/PhysRevB.79.134517}
}

@article{He2009PRB,
  author = {He, Lianyi and Zhuang, Pengfei},
  title = {Stable {Sarma} state in two-band {Fermi} systems},
  journal = {Physical Review B},
  volume = {79},
  number = {2},
  pages = {024511},
  year = {2009},
  doi = {10.1103/PhysRevB.79.024511},
  url = {https://doi.org/10.1103/PhysRevB.79.024511}
}

@article{Matsumura2026PRB,
  author = {Matsumura, Hiroki and Takahashi, Yuki and Matsubayashi, Riku and
            Kinjo, Katsuki and Kitagawa, Shunsaku and Ishida, Kenji and
            Tokunaga, Yo and Sakai, Hironori and Kambe, Shinsaku and
            Kimata, Motoi and Nakamura, Ai and Shimizu, Yusei and
            Homma, Yoshiya and Li, Dexin and Honda, Fuminori and
            Miyake, Atsushi and Aoki, Dai and Furukawa, Tetsuya and Sasaki, Takahiro},
  title = {Intimate relationship between spin configuration in the triplet pair and superconductivity in {UTe$_2$}},
  journal = {Phys. Rev. B},
  volume = {113},
  number = {9},
  pages = {094506},
  year = {2026},
  doi = {10.1103/xr3p-cxbt},
  url = {https://doi.org/10.1103/xr3p-cxbt}
}

@article{Clogston1962PRL,
  author = {Clogston, A. M.},
  title = {Upper Limit for the Critical Field in Hard Superconductors},
  journal = {Physical Review Letters},
  volume = {9},
  pages = {266--267},
  year = {1962},
  doi = {10.1103/PhysRevLett.9.266},
  url = {https://doi.org/10.1103/PhysRevLett.9.266}
}

@article{Chandrasekhar1962APL,
  author = {Chandrasekhar, B. S.},
  title = {A Note on the Maximum Critical Field of High-Field Superconductors},
  journal = {Applied Physics Letters},
  volume = {1},
  pages = {7--8},
  year = {1962},
  doi = {10.1063/1.1777362},
  url = {https://doi.org/10.1063/1.1777362}
}

@article{Ran2019NatPhys,
  author = {Ran, Sheng and Liu, I-Lin and Eo, Yun Suk and Campbell, Daniel J. and Neves, Paul M. and Fuhrman, Wesley T. and Saha, Shanta R. and Eckberg, Christopher and Kim, Hyunsoo and Graf, David and Balakirev, Fedor and Singleton, John and Paglione, Johnpierre and Butch, Nicholas P.},
  title = {Extreme magnetic field-boosted superconductivity},
  journal = {Nat. Phys.},
  volume = {15}, pages = {1250--1254}, year = {2019},
  doi = {10.1038/s41567-019-0670-x},
  url = {https://doi.org/10.1038/s41567-019-0670-x}
}

@article{Christovam2024PRR,
  author = {Christovam, Denise S. and Sundermann, Martin and Marino, Andrea
            and Takegami, Daisuke and Falke, Johannes and Dolmantas, Paulius
            and Harder, Manuel and Gretarsson, Hlynur and Keimer, Bernhard
            and Gloskovskii, Andrei and Haverkort, Maurits W. and Elfimov, Ilya
            and Zwicknagl, Gertrud and Andreev, Alexander V. and Havela, Ladislav
            and Bordelon, Mitchell M. and Bauer, Eric D. and Rosa, Priscila F. S.
            and Severing, Andrea and Tjeng, Liu Hao},
  title = {Stabilization of {U} {$5f^2$} configuration in {UTe$_2$} through {U} {$6d$} dimers in the presence of {Te2} chains},
  journal = {Phys. Rev. Research},
  volume = {6},
  pages = {033299},
  year = {2024},
  doi = {10.1103/PhysRevResearch.6.033299},
  url = {https://doi.org/10.1103/PhysRevResearch.6.033299}
}

@article{Gutzwiller1963PRL,
  author = {Gutzwiller, Martin C.},
  title = {Effect of Correlation on the Ferromagnetism of Transition Metals},
  journal = {Phys. Rev. Lett.},
  volume = {10},
  pages = {159--162},
  year = {1963},
  doi = {10.1103/PhysRevLett.10.159},
  url = {https://doi.org/10.1103/PhysRevLett.10.159}
}

@article{Rice1985PRL,
  author = {Rice, T. M. and Ueda, K.},
  title = {{Gutzwiller} Variational Approximation to the Heavy-Fermion Ground State of the Periodic {Anderson} Model},
  journal = {Phys. Rev. Lett.},
  volume = {55},
  pages = {995--998},
  year = {1985},
  doi = {10.1103/PhysRevLett.55.995},
  url = {https://doi.org/10.1103/PhysRevLett.55.995}
}

@article{Giannozzi2009JPCM,
  author = {Giannozzi, P. and Baroni, S. and Bonini, N. and Calandra, M. and Car, R.
            and Cavazzoni, C. and Ceresoli, D. and Chiarotti, G. L. and Cococcioni, M.
            and Dabo, I. and Dal Corso, A. and de Gironcoli, S. and Fabris, S.
            and Fratesi, G. and Gebauer, R. and Gerstmann, U. and Gougoussis, C.
            and Kokalj, A. and Lazzeri, M. and Martin-Samos, L. and Marzari, N.
            and Mauri, F. and Mazzarello, R. and Paolini, S. and Pasquarello, A.
            and Paulatto, L. and Sbraccia, C. and Scandolo, S. and Sclauzero, G.
            and Seitsonen, A. P. and Smogunov, A. and Umari, P. and Wentzcovitch, R. M.},
  title = {{QUANTUM ESPRESSO}: a modular and open-source software project for quantum simulations of materials},
  journal = {J. Phys.: Condens. Matter},
  volume = {21}, number = {39}, pages = {395502}, year = {2009},
  doi = {10.1088/0953-8984/21/39/395502},
  url = {https://doi.org/10.1088/0953-8984/21/39/395502}
}

@article{Coleman1984PRB,
  author = {Coleman, Piers},
  title = {New approach to the mixed-valence problem},
  journal = {Phys. Rev. B},
  volume = {29},
  pages = {3035},
  year = {1984},
  doi = {10.1103/PhysRevB.29.3035},
  url = {https://doi.org/10.1103/PhysRevB.29.3035}
}

@book{Coleman2015CUP,
  author    = {Coleman, Piers},
  title     = {Introduction to Many-Body Physics},
  publisher = {Cambridge University Press},
  year      = {2015},
  isbn      = {9780521864886},
  doi       = {10.1017/CBO9781139020916},
  url       = {https://doi.org/10.1017/CBO9781139020916}
}

@article{Coleman1987PRB,
  author  = {Coleman, Piers},
  title   = {Mixed valence as an almost broken symmetry},
  journal = {Phys. Rev. B},
  volume  = {35},
  pages   = {5072--5116},
  year    = {1987},
  doi     = {10.1103/PhysRevB.35.5072},
  url     = {https://doi.org/10.1103/PhysRevB.35.5072}
}

@article{Millis1987PRB,
  author  = {Millis, A. J. and Lee, P. A.},
  title   = {Large-orbital-degeneracy expansion for the lattice {Anderson} model},
  journal = {Phys. Rev. B},
  volume  = {35},
  pages   = {3394--3414},
  year    = {1987},
  doi     = {10.1103/PhysRevB.35.3394},
  url     = {https://doi.org/10.1103/PhysRevB.35.3394}
}

@article{Miao2020PRL,
  author  = {Miao, Lin and Liu, Shouzheng and Xu, Yishuai and Kotta, Erica C.
             and Kang, Chang-Jong and Ran, Sheng and Paglione, Johnpierre
             and Kotliar, Gabriel and Butch, Nicholas P. and Denlinger, Jonathan D.
             and Wray, L. Andrew},
  title   = {Low Energy Band Structure and Symmetries of {UTe$_2$}
             from Angle-Resolved Photoemission Spectroscopy},
  journal = {Physical Review Letters},
  volume  = {124},
  pages   = {076401},
  year    = {2020},
  doi     = {10.1103/PhysRevLett.124.076401},
  url     = {https://doi.org/10.1103/PhysRevLett.124.076401}
}

@article{Mostofi2008CPC,
  author  = {Mostofi, Arash A. and Yates, Jonathan R. and Lee, Young-Su and Souza, Ivo and Vanderbilt, David and Marzari, Nicola},
  title   = {wannier90: A tool for obtaining maximally-localised Wannier functions},
  journal = {Computer Physics Communications},
  volume  = {178},
  pages   = {685--699},
  year    = {2008},
  doi     = {10.1016/j.cpc.2007.11.016},
  url     = {https://doi.org/10.1016/j.cpc.2007.11.016}
}

@article{Racah1943PhysRev,
  author  = {Racah, Giulio},
  title   = {Theory of Complex Spectra. {III}},
  journal = {Physical Review},
  volume  = {63},
  pages   = {367--382},
  year    = {1943},
  doi     = {10.1103/PhysRev.63.367},
  url     = {https://doi.org/10.1103/PhysRev.63.367}
}

@article{Ishidzu1950JPSJ,
  author  = {Ishidzu, Takehiko and Obi, Shin-ya},
  title   = {Structure of the $f^n$ Electron Configurations. ({I}) Coefficients of Fractional Parentage of $f^3$},
  journal = {Journal of the Physical Society of Japan},
  volume  = {5},
  pages   = {142--144},
  year    = {1950},
  doi     = {10.1143/JPSJ.5.142},
  url     = {https://doi.org/10.1143/JPSJ.5.142}
}

@article{Matsumura2023JPSJ,
  author  = {Matsumura, H. and Fujibayashi, H. and Kinjo, K.
             and Kitagawa, S. and Ishida, K. and Tokunaga, Y.
             and Sakai, H. and Kambe, S. and Nakamura, A.
             and Shimizu, Y. and Homma, Y. and Li, D.
             and Honda, F. and Aoki, D.},
  title   = {Large Reduction in the {$a$}-axis Knight Shift
             on {UTe$_2$} with {$T_{\rm c}=2.1$ K}},
  journal = {J. Phys. Soc. Jpn.},
  volume  = {92},
  pages   = {063701},
  year    = {2023},
  doi     = {10.7566/JPSJ.92.063701},
  url     = {https://doi.org/10.7566/JPSJ.92.063701}
}

@article{Ishizuka2021PRB,
  author  = {Ishizuka, Jun and Yanase, Youichi},
  title   = {Periodic {Anderson} model for magnetism and superconductivity in {UTe$_2$}},
  journal = {Phys. Rev. B},
  volume  = {103},
  pages   = {094504},
  year    = {2021},
  doi     = {10.1103/PhysRevB.103.094504},
  url     = {https://doi.org/10.1103/PhysRevB.103.094504}
}

@article{Yang1998PRB,
  author  = {Yang, Kun and Sondhi, S. L.},
  title   = {Response of a {$d_{x^2-y^2}$} superconductor to a {Zeeman} magnetic field},
  journal = {Phys. Rev. B},
  volume  = {57},
  pages   = {8566--8570},
  year    = {1998},
  doi     = {10.1103/PhysRevB.57.8566},
  url     = {https://doi.org/10.1103/PhysRevB.57.8566}
}

@article{Chubukov2003PRL,
  author  = {Chubukov, Andrey V. and Finkel'stein, Alexander M. and Haslinger, Robert and Morr, Dirk K.},
  title   = {First-Order Superconducting Transition near a Ferromagnetic Quantum Critical Point},
  journal = {Phys. Rev. Lett.},
  volume  = {90},
  pages   = {077002},
  year    = {2003},
  doi     = {10.1103/PhysRevLett.90.077002},
  url     = {https://doi.org/10.1103/PhysRevLett.90.077002}
}

@article{Cavanagh2023PRB,
  author  = {Cavanagh, D. C. and Agterberg, Daniel F. and Brydon, P. M. R.},
  title   = {Pair breaking in superconductors with strong spin-orbit coupling},
  journal = {Phys. Rev. B},
  volume  = {107},
  pages   = {L060504},
  year    = {2023},
  doi     = {10.1103/PhysRevB.107.L060504},
  url     = {https://doi.org/10.1103/PhysRevB.107.L060504}
}

@article{Nakamine2019JPSJ,
  author  = {Nakamine, Genki and Kitagawa, Shunsaku and Ishida, Kenji and
             Tokunaga, Yo and Sakai, Hironori and Kambe, Shinsaku and
             Nakamura, Ai and Shimizu, Yusei and Homma, Yoshiya and
             Li, Dexin and Honda, Fuminori and Aoki, Dai},
  title   = {Superconducting Properties of Heavy Fermion {UTe$_2$} Revealed by {$^{125}$Te}-nuclear Magnetic Resonance},
  journal = {J. Phys. Soc. Jpn.},
  volume  = {88},
  pages   = {113703},
  year    = {2019},
  doi     = {10.7566/JPSJ.88.113703},
  url     = {https://doi.org/10.7566/JPSJ.88.113703}
}

@article{Nakamine2021PRB,
  author  = {Nakamine, Genki and Kinjo, Katsuki and Kitagawa, Shunsaku and
             Ishida, Kenji and Tokunaga, Yo and Sakai, Hironori and
             Kambe, Shinsaku and Nakamura, Ai and Shimizu, Yusei and
             Homma, Yoshiya and Li, Dexin and Honda, Fuminori and Aoki, Dai},
  title   = {Anisotropic response of spin susceptibility in the superconducting state of {UTe$_2$} probed with {$^{125}$Te}-{NMR} measurement},
  journal = {Phys. Rev. B},
  volume  = {103},
  pages   = {L100503},
  year    = {2021},
  doi     = {10.1103/PhysRevB.103.L100503},
  url     = {https://doi.org/10.1103/PhysRevB.103.L100503}
}

@article{Fujibayashi2022JPSJ,
  author  = {Fujibayashi, Hiroki and Nakamine, Genki and Kinjo, Katsuki and
             Kitagawa, Shunsaku and Ishida, Kenji and Tokunaga, Yo and
             Sakai, Hironori and Kambe, Shinsaku and Nakamura, Ai and
             Shimizu, Yusei and Homma, Yoshiya and Li, Dexin and
             Honda, Fuminori and Aoki, Dai},
  title   = {Superconducting Order Parameter in {UTe$_2$} Determined by {Knight} Shift Measurement},
  journal = {J. Phys. Soc. Jpn.},
  volume  = {91},
  pages   = {043705},
  year    = {2022},
  doi     = {10.7566/JPSJ.91.043705},
  url     = {https://doi.org/10.7566/JPSJ.91.043705}
}

@article{Youn2012PRB,
  author  = {Youn, Suk Joo and Fischer, Mark H. and Rhim, S. H. and
             Sigrist, Manfred and Agterberg, Daniel F.},
  title   = {Role of strong spin-orbit coupling in the superconductivity of the hexagonal pnictide {SrPtAs}},
  journal = {Phys. Rev. B},
  volume  = {85},
  pages   = {220505},
  year    = {2012},
  doi     = {10.1103/PhysRevB.85.220505},
  url     = {https://doi.org/10.1103/PhysRevB.85.220505}
}

@article{Skurativska2021PRR,
  author  = {Skurativska, Anastasiia and Sigrist, Manfred and Fischer, Mark H.},
  title   = {Spin response and topology of a staggered-{Rashba} superconductor},
  journal = {Phys. Rev. Research},
  volume  = {3},
  pages   = {033133},
  year    = {2021},
  doi     = {10.1103/PhysRevResearch.3.033133},
  url     = {https://doi.org/10.1103/PhysRevResearch.3.033133}
}

@article{Chandra2013Nature,
  author  = {Chandra, Premala and Coleman, Piers and Flint, Rebecca},
  title   = {Hastatic order in the heavy-fermion compound {URu$_2$Si$_2$}},
  journal = {Nature},
  volume  = {493},
  pages   = {621--626},
  year    = {2013},
  doi     = {10.1038/nature11820},
  url     = {https://doi.org/10.1038/nature11820}
}

@article{Chandra2015PRB,
  author  = {Chandra, Premala and Coleman, Piers and Flint, Rebecca},
  title   = {Hastatic order in {URu$_2$Si$_2$}: Hybridization with a twist},
  journal = {Phys. Rev. B},
  volume  = {91},
  pages   = {205103},
  year    = {2015},
  doi     = {10.1103/PhysRevB.91.205103},
  url     = {https://doi.org/10.1103/PhysRevB.91.205103}
}

\vspace{0.5em}
\noindent\textbf{Acknowledgements}\par
\noindent
We thank B. Ramshaw for useful discussion. This work is supported by the NSERC Discovery Grant No. 2022-04601 and NSERC CREATE program No. 575280-2023. H. Y. K. acknowledges support from the Canada Research Chairs Program No. CRC-2019-00147. E. B.-B. acknowledges support from the Fonds de recherche du Québec (FRQ) under Grant No. 371816.
This research was enabled in part by support provided by Compute Ontario,  Calcul Québec, and the Digital Research Alliance of Canada.

\vspace{0.5em}
\noindent\textbf{Author contributions}\par
\noindent
H.X. carried out the derivation of the periodic Anderson model, performed the numerical calculations of $g$-factor, susceptibility and BCS theory. E.B.-B. calculated local many-body states and projection coefficients onto fermion operators. H.-Y.K. conceived the project and supervised the research. All authors discussed the results and contributed to writing the manuscript.

\vspace{0.5em}
\noindent\textbf{Competing interests}\par
\noindent
The authors declare no competing interests.

\end{document}


\title{{Supplementary Material for ``Determining the Pauli limit in UTe$_2$ from momentum-dependent $g$-factor"}}
\author{Haoting Xu}
\affiliation{Department of Physics, University of Toronto, 60 St. George St., Toronto, Ontario, Canada M5S 1A7}
\author{Étienne B.-Blanchet}
\affiliation{Department of Physics, University of Toronto, 60 St. George St., Toronto, Ontario, Canada M5S 1A7}
\author{Hae-Young Kee}
\email[]{hy.kee@utoronto.ca}
\affiliation{Department of Physics, University of Toronto, 60 St. George St., Toronto, Ontario, Canada M5S 1A7}
\affiliation{Canadian Institute for Advanced Research, CIFAR Program in Quantum Materials, Toronto, Ontario, Canada M5G 1M1}
\date{\today}

\maketitle

\section{Tight-binding model for the conduction bands}

In this section, we present the tight-binding Hamiltonian for the conduction electrons and specify the hopping parameters used in our calculations. The ordered basis $(d_{\mathrm L\vb{k}s},d_{\mathrm T\vb{k}s},p_{\mathrm A\vb{k}s},p_{\mathrm B\vb{k}s})^{\mathsf T}$ gives the conduction matrix
\begin{equation}
\label{eq:conduction}
\mathcal H_{d,p}(\vb{k})=
\begin{pmatrix}
H_d^{ }(\vb{k})&H_{dp}^{ }(\vb{k})\\
[H_{dp}^{ }(\vb{k})]^\dagger&H_p^{ }(\vb{k})
\end{pmatrix}.
\end{equation}
The U block acts on $(d_{\mathrm L\vb{k}s},d_{\mathrm T\vb{k}s})^{\mathsf T}$ and contains an energy difference $t_{dc}$ between the two U-dimers, 
\begin{equation}
H_d^{ }(\vb{k})=
\begin{pmatrix}
\epsilon_d-2t_{da}\cos(k_a a)-2t_{db}\cos(k_b b)& -t_{dc}-2t'_{da}\cos(k_a a)-4t^\prime_{dc}e^{-ik_c c/2}\cos\tfrac{k_a a}{2}\cos\tfrac{k_b b}{2}\\[5pt]
-t_{dc}-2t'_{da}\cos(k_a a)-4t^\prime_{dc}e^{+ik_c c/2}\cos\tfrac{k_a a}{2}\cos\tfrac{k_b b}{2}&\epsilon_d-2t_{da}\cos(k_a a)-2t_{db}\cos(k_b b)
\end{pmatrix}.
\end{equation}
The Te block acts on $(p_{\mathrm A\vb{k}s},p_{\mathrm B\vb{k}s})^{\mathsf T}$, with the $p_y$ on-site energy on the diagonal and the A--B transfer off diagonal:
\begin{equation}
H_p^{ }(\vb{k})=
\begin{pmatrix}
\epsilon_p&- t_{pb}(1+ e^{+ik_b b})-2t_{pc}\cos\tfrac{k_c c}{2}\cos\tfrac{k_a a}{2}\cos\tfrac{k_b b}{2}\\[5pt]
-t_{pb}(1+e^{-ik_b b})-2t_{pc}\cos\tfrac{k_c c}{2}\cos\tfrac{k_a a}{2}\cos\tfrac{k_b b}{2}&\epsilon_p
\end{pmatrix}.
\end{equation}
The $d$--$p$ block has rows $(d_{\mathrm L\vb{k}s},d_{\mathrm T\vb{k}s})$ and columns $(p_{\mathrm A\vb{k}s},p_{\mathrm B\vb{k}s})^{\mathsf T}$, 
\begin{equation}
H_{dp}^{ }(\vb{k})=\frac{t_{dp}}4(1+e^{-ik_a a})
\begin{pmatrix}1&-1\\1&-1\end{pmatrix}.
\end{equation}
The minus sign in the second column comes from the fact that $t_{dp}$ is odd in $y$ due to the $p_y$ and $d_{z^2}$ orbitals. 
The conduction parameters, in eV, are
\begin{equation}
\begin{aligned}
\epsilon_d&=0.19027,&\epsilon_p&=-1.56841 &t_{dp}&=0.09,& t_{pb}&=-1.50,& t_{pc}&=-0.05\\
t_{da}&=0.15,&t_{db}&=0.01,& t_{dc}&=0.40,&t^\prime_{da}&=0.08,&t^\prime_{dc}&=-0.03.
\end{aligned}
\label{eq:conduction-values}
\end{equation}

\begin{figure}
\centering
\includegraphics[width=\textwidth]{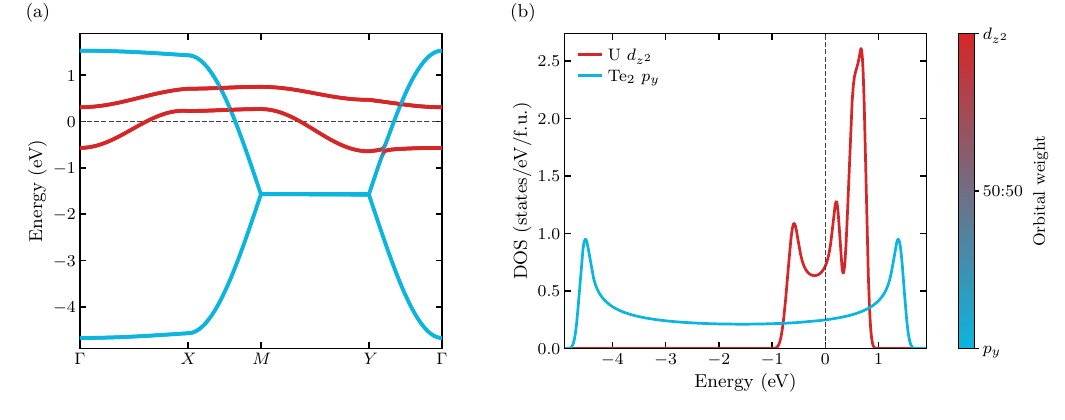}
\caption{Conduction tight-binding model of Eqs.~\eqref{eq:conduction} and \eqref{eq:conduction-values}. (a) All four spin-degenerate bands on the path of $\Gamma-X-M-Y-\Gamma$, colored by U $d(A_g)$ (red) and Te$_2$ $p_y$ (light blue) weight. (b) Spin-summed partial DOS in the same colors. A Gaussian of standard deviation $0.06$ eV smooths the DOS for display. Each component integrates to two states per UTe$_2$ formula unit (f.u.). Dashed lines mark $\mu=0$; the calculation retains the original parameters, before coupling to $\eta$.}
\label{fig:conduction-bands}
\end{figure}

The band dispersion and partial density of states obtained from diagonalizing the $\mathcal H_{d,p}$ Hamiltonian are shown in Fig.~\ref{fig:conduction-bands}. Summing over the partial density of states to the Fermi-surface gives the total orbital filling per site
\begin{equation}
    n_{p_y} = 1.35,\ n_{d} = 0.65. 
\end{equation}

\section{\texorpdfstring{Crystal field states of $f^2$ and $f^3$ under $D_{2h}$}{Crystal field states of f2 and f3 under D2h}}

In this section, we detail the construction and diagonalization of the crystal-electric-field (CEF) Hamiltonian used to obtain the local $5f^2$ and $5f^3$ wavefunctions in the main text. Under strong spin-orbit coupling, Hund's rules and $LS$ coupling yield lowest-$J$ multiplets of $J=4$ for the $5f^2$ configuration and $J=9/2$ for the $5f^3$ configuration. In the orthorhombic $D_{2h}$ point-group symmetry, time-reversal invariance and lattice reflection symmetries restrict the CEF Hamiltonian $\mathcal{H}_{\mathrm{CEF}}$ to Stevens operators $O_k^q$ with even rank $k \in \{2,4,6\}$ and even projection $q \ge 0$,
\begin{equation}\label{eq:cef-ham}
    \mathcal{H}_{\mathrm{CEF}} = B_2^0 O_2^0 + B_2^2 O_2^2 + B_4^0 O_4^0 + B_4^2 O_4^2 + B_4^4 O_4^4 + B_6^0 O_6^0 + B_6^2 O_6^2 + B_6^4 O_6^4 + B_6^6 O_6^6.
\end{equation}

We estimate all nine Stevens parameters $B_k^q$ using a point-charge model implemented with \textsc{PyCrystalField}~\cite{Scheie2021JAC}. We place a fixed $-2e$ ligand charge on each of the four nearest $\mathrm{Te1}$ sites and four nearest $\mathrm{Te2}$ sites surrounding the uranium ion. Evaluating the resulting electrostatic potential over the $J=4$ and $J=9/2$ manifolds gives the Stevens coefficients listed in Table~\ref{tab:stevens-coefficients}.
\\

\begin{table}[htb]
\centering
\caption{Point-charge Stevens coefficients (in meV) $B_k^q$ entering Eq.~\eqref{eq:cef-ham} for the $5f^2$ ($J=4$) and $5f^3$ ($J=9/2$) manifolds.}
\label{tab:stevens-coefficients}
\begin{tabular}{ccr@{\qquad\qquad}ccr}
\toprule
Configuration & Coefficient & Value & Configuration & Coefficient & Value \\
\midrule
$f^2$ & $B_2^0$ & $-0.55921483$ & $f^3$ & $B_2^0$ & $-0.19655902$ \\
 & $B_2^2$ & $-0.13009831$ & & $B_2^2$ & $-0.04572839$ \\
 & $B_4^0$ & $0.01039529$ & & $B_4^0$ & $0.00588647$ \\
 & $B_4^2$ & $-0.05459893$ & & $B_4^2$ & $-0.0309174$ \\
 & $B_4^4$ & $-0.01795454$ & & $B_4^4$ & $-0.01016701$ \\
 & $B_6^0$ & $9.86 \cdot 10^{-6}$ & & $B_6^0$ & $-1.164 \cdot 10^{-5}$ \\
 & $B_6^2$ & $7.816 \cdot 10^{-5}$ & & $B_6^2$ & $-9.226 \cdot 10^{-5}$ \\
 & $B_6^4$ & $-9.633 \cdot 10^{-5}$ & & $B_6^4$ & $0.00011371$ \\
 & $B_6^6$ & $-0.00044973$ & & $B_6^6$ & $0.00053085$ \\
\bottomrule
\end{tabular}
\end{table}

Diagonalizing $\mathcal{H}_{\mathrm{CEF}}$ within each $J$ manifold, we retain the lowest-energy $5f^2$ singlet and lowest-energy $5f^3$ Kramers doublet. Choosing the quantization axis along $c$ with $(x,y,z)\parallel(a,b,c)$ and basis states $|J,m\rangle_c$ ($J_c = m$ in units of $\hbar$), the resulting ground-state wavefunctions are
\begin{equation}
\begin{aligned}
|f^2_{A_g}\rangle
&=a_4\bigl(|4,-4\rangle_c+|4,4\rangle_c\bigr)+a_2\bigl(|4,-2\rangle_c+|4,2\rangle_c\bigr)+a_0|4,0\rangle_c,\\
|f^3_{\pm}\rangle_c
&=b_9|\tfrac92,\pm\tfrac92\rangle_c+b_5|\tfrac92,\pm\tfrac52\rangle_c+b_1|\tfrac92,\pm\tfrac12\rangle_c+b_3|\tfrac92,\mp\tfrac32\rangle_c+b_7|\tfrac92,\mp\tfrac72\rangle_c.
\end{aligned}
\label{eq:sm-cef-states}
\end{equation}
Here $s=\pm$ labels the $c$-quantized Kramers doublet partners, related by time reversal $\Theta$ via $\Theta|f^3_+\rangle=|f^3_-\rangle$ and $\Theta|f^3_-\rangle=-|f^3_+\rangle$. The real coefficients in Table~\ref{tab:sm-cef-coefficients} normalize these states up to the stated numerical precision.
\\

\begin{table}[htb]
\centering
\caption{Expansion coefficients of the lowest-energy CEF states in Eq.~\eqref{eq:sm-cef-states}.}
\label{tab:sm-cef-coefficients}
\begin{tabular}{ccr@{\qquad\qquad}ccr}
\toprule
Configuration & Coefficient & Value & Configuration & Coefficient & Value \\
\midrule
$f^2$ & $a_4$ & $0.508562$ & $f^3$ & $b_9$ & $0.480702$ \\
 & $a_2$ & $0.489880$ & & $b_5$ & $0.743012$ \\
 & $a_0$ & $-0.052576$ & & $b_1$ & $-0.066343$ \\
 & & & & $b_3$ & $-0.028099$ \\
 & & & & $b_7$ & $-0.460073$ \\
\bottomrule
\end{tabular}
\end{table}

The $g$-tensor for the Kramers doublet of the $5f^3$ ground state is obtained by projecting the $J=9/2$ Zeeman interaction onto the low-energy doublet subspace. Denoting by $\ket{f^3_\pm}_\nu$ the time-reversal-related doublet states quantized along field axis $\nu \in \{a,b,c\}$ (with $\ket{f^3_-}_\nu = \Theta\ket{f^3_+}_\nu$), the effective $g$-factor along axis $\nu$ is given by
\begin{equation}\label{eq:g-eta}
    g_{\eta,\nu} = 2\,g_J \bra{f^3_+}_{\nu} J_\nu \ket{f^3_+}_{\nu},
\end{equation}
where $g_J$ is the Land\'{e} $g$-factor for $J=9/2$. Evaluating Eq.~\eqref{eq:g-eta} yields $(g_{\eta,a}, g_{\eta,b}, g_{\eta,c}) = (-3.0638,\, 0.8874,\, 2.4439)$.

\section{Estimation of hopping amplitudes}\label{sect:hopping-amplitudes}
We estimate the bare $f$--$d$ and $f$--$p$ hoppings from a DFT+U calculation in Quantum ESPRESSO~\cite{Giannozzi2009JPCM} with spin--orbit coupling and Hubbard repulsion $U=2$~eV on the U $5f$ shell. Using Wannier90~\cite{Mostofi2008CPC}, we express the Hamiltonian in a localized basis of U $5f$, U $6d$, and Te $5p$ orbitals. The hopping $t^0_{\alpha,\beta}$ transfers an electron from a neighboring U $d_{z^2}$ or Te$_2$ $p_y$ orbital $\beta$ into a real $5f$ orbital $\alpha$ on the lower U site $(i,\mathrm L)$, while preserving the bare electron spin. 

Table~\ref{tab:sm-bare-hopping} lists the seven bonds from $(i,\mathrm L)$, with $(x,y,z)$ aligned along the crystallographic $(a,b,c)$ axes. On the $\pm a$ bonds to the lower U sites in cells $i\pm a$, we retain the orbital products even under reflection in $y$ and $z$, as in $H_{fd}$. The $+c$ bond is connecting the lower (L) and top (T) U site within one primitive cell. 
The Te$_2$ site $(i,\mathrm A)$ lies in the positive $a$ and $b$ directions from $(i,\mathrm L)$, and reflections in $x$ and $y$ generate the remaining three Te$_2$ bonds with signs fixed by the parities of $p_y$ and $\alpha$.

\begin{table}[b]
\caption{Bare hopping amplitudes $t^0$ (meV) from the indicated U $d_{z^2}$ and Te$_2$ $p_y$ neighbors into each real $5f$ orbital $\alpha$ at $(i,\mathrm L)$.}
\label{tab:sm-bare-hopping}
\centering\footnotesize\setlength{\tabcolsep}{1pt}
\begin{tabular*}{\columnwidth}{@{\extracolsep{\fill}}lrrrrrrr@{}}
\toprule
 & \multicolumn{3}{c}{U $d_{z^2}$} & \multicolumn{4}{c}{Te$_2$ $p_y$} \\
\cmidrule(lr){2-4}\cmidrule(lr){5-8}
$\alpha$ & $+a$ & $-a$ & $+c$ & $(i,\mathrm A)$ & $(i,\mathrm B)$ & $(i{-}a,\mathrm A)$ & $(i{-}a,\mathrm B)$ \\
\midrule
$f_{z^3}$          & $0$      & $0$      & $-353.1$ & $-29.3$ & $29.3$   & $-29.3$  & $29.3$ \\
$f_{xz^2}$         & $-137.5$ & $137.5$  & $0$      & $184.6$ & $-184.6$ & $-184.6$ & $184.6$ \\
$f_{yz^2}$         & $0$      & $0$      & $0$      & $74.3$  & $74.3$   & $74.3$   & $74.3$ \\
$f_{z(x^2-y^2)}$   & $0$      & $0$      & $19.6$   & $261.4$ & $-261.4$ & $261.4$  & $-261.4$ \\
$f_{xyz}$          & $0$      & $0$      & $0$      & $107.4$ & $107.4$  & $-107.4$ & $-107.4$ \\
$f_{x(x^2-3y^2)}$  & $90.6$   & $-90.6$  & $0$      & $160.3$ & $-160.3$ & $-160.3$ & $160.3$ \\
$f_{y(3x^2-y^2)}$  & $0$      & $0$      & $0$      & $116.5$ & $116.5$  & $116.5$  & $116.5$ \\
\bottomrule
\end{tabular*}
\end{table}

Within the retained ionic states, adding an electron connects the $f^2_{A_g}$ singlet to either member $s=\pm_c$ of the $f^3_{\Gamma_{5u}}$ doublet. Defining $X^\dagger_{i\mathrm Ls}=\bigl(|f^3_{\Gamma_{5u},s}\rangle\langle f^2_{A_g}|\bigr)_{i\mathrm L}$, the creation operator for orbital $\alpha$ and physical spin $\sigma$ projects as
\begin{equation}
f^\dagger_{i\mathrm L,\alpha\sigma} \rightarrow \sum_s F_{\alpha\sigma,s}\,X^\dagger_{i\mathrm Ls}, \qquad F_{\alpha\sigma,s}=\langle f^3_{\Gamma_{5u},s}|f^\dagger_{\alpha\sigma}|f^2_{A_g}\rangle .
\label{eq:sm-addition-operator}
\end{equation}
To evaluate $F_{\alpha\sigma,s}$ in Eq.~\eqref{eq:sm-addition-operator}, we expand the ionic states in their angular-momentum basis, where $L_n$, $S_n$, and $J_n$ denote the orbital, spin, and total angular momenta of the $f^n$ ion. The $f^2$ crystal-field singlet belongs to $^{3}H_4$ with $(L_2,S_2,J_2)=(5,1,4)$, and the $f^3$ doublet belongs to $^{4}I_{9/2}$ with $(L_3,S_3,J_3)=(6,\tfrac32,\tfrac92)$. Within each multiplet, $|M\rangle=|J_n,M\rangle$ has projection $M$ along $c$, and the crystal-field amplitudes are $a_{|M|}$ for the singlet and $b_{2|M|}$ for the doublet with paired signs corresponding to $s=\pm_c$,
\begin{equation}
|f^2_{A_g}\rangle = a_0|0\rangle+a_2\bigl(|2\rangle+|-2\rangle\bigr)+a_4\bigl(|4\rangle+|-4\rangle\bigr), \qquad |f^3_{\Gamma_{5u},\pm_c}\rangle = b_9|\pm\tfrac92\rangle+b_5|\pm\tfrac52\rangle+b_1|\pm\tfrac12\rangle+b_3|\mp\tfrac32\rangle+b_7|\mp\tfrac72\rangle .
\label{eq:sm-cef-j}
\end{equation}
We resolve each $|J_n,M\rangle$ into product kets $|M_L,M_S\rangle_n\equiv|L_n,M_L\rangle|S_n,M_S\rangle$. The amplitudes $A_{M_L,M_S}$ for $f^2$ and $B^s_{M'_L,M'_S}$ for $f^3$ equal the crystal-field coefficients in Eq.~\eqref{eq:sm-cef-j} multiplied by the Clebsch--Gordan coefficients coupling $L_n$ and $S_n$ to $J_n$, with $M=M_L+M_S$ and $M'=M'_L+M'_S$,
\begin{equation}
A_{M_L,M_S}=\langle M|f^2_{A_g}\rangle\,\langle L_2,\!M_L;S_2,\!M_S\mid J_2,\!M\rangle, \qquad B^s_{M'_L,M'_S}=\langle M'|f^3_{\Gamma_{5u},s}\rangle\,\langle L_3,\!M'_L;S_3,\!M'_S\mid J_3,\!M'\rangle .
\label{eq:sm-cef-ls}
\end{equation}
The operator $f^\dagger_{m_l\sigma}$ adds a third electron with orbital projection $m_l$ and spin projection $\sigma=\pm\tfrac12$. Using the coefficient of fractional parentage (CFP) method~\cite{Racah1943PhysRev,Ishidzu1950JPSJ}, the matrix element between the $^3H$ ($L_2=5, S_2=1$) and $^4I$ ($L_3=6, S_3=\tfrac32$) terms evaluates to
\begin{equation}
{}_3\langle M'_L,M'_S|f^\dagger_{m_l\sigma}|M_L,M_S\rangle_2 = \sqrt{3}\,C_{\rm CFP}\,\langle L_2,M_L;3,m_l\mid L_3,M'_L\rangle\,\langle S_2,M_S;\tfrac12,\sigma\mid S_3,M'_S\rangle ,
\label{eq:sm-addition-ls}
\end{equation}
where $C_{\rm CFP}$ is the CFP connecting $^4I$ to the $^3H$ parent, and the Clebsch--Gordan coefficients couple the orbital and spin angular momenta with $M'_L=M_L+m_l$ and $M'_S=M_S+\sigma$.

For a real orbital $\alpha$ with spherical-harmonic expansion coefficients $\langle3,m_l|\alpha\rangle$ ($m_l=-3,\ldots,3$), multiplying Eq.~\eqref{eq:sm-addition-ls} by $\langle3,m_l|\alpha\rangle$, $A_{M_L,M_S}$, and $\bigl(B^s_{M'_L,M'_S}\bigr)^*$ and summing over projections yields
\begin{equation}
F_{\alpha\sigma,s} = \sum_{M_L,M_S,m_l} \langle3,m_l|\alpha\rangle\,A_{M_L,M_S}\,\bigl(B^s_{M'_L,M'_S}\bigr)^* \,{}_3\langle M'_L,M'_S|f^\dagger_{m_l\sigma}|M_L,M_S\rangle_2 .
\label{eq:sm-addition-expanded}
\end{equation}

With $X^\dagger_{i\mathrm Ls}=\eta^\dagger_{i\mathrm Ls}\Phi_{i\mathrm L}$, the uniform boson expectation value $\Phi=\langle\Phi_{i\mathrm L}\rangle=\sqrt{1-\langle n_\eta\rangle}\simeq0.93$ rescales each hopping. In the $c$-axis basis, row $s$ of a Pauli matrix labels the ionic doublet and column $\sigma$ labels the conduction spin, giving for the two independent U $d_{z^2}$ bonds
\begin{equation}
i t^x_{fd}\,\sigma^x_{s\sigma} = \Phi\sum_\alpha t^0_{\alpha,d_{z^2}}(i+a,\mathrm L)\,F_{\alpha\sigma,s}, \qquad i t^z_{fd}\,\sigma^z_{s\sigma} = \Phi\sum_\alpha t^0_{\alpha,d_{z^2}}(i,\mathrm T)\,F_{\alpha\sigma,s}.
\label{eq:sm-fd-amplitudes}
\end{equation}
On the $+a$ bond, $f_{xz^2}$ and $f_{x(x^2-3y^2)}$ contribute to the $i\sigma^x$ term, whereas on the $+c$ bond, $f_{z^3}$ and $f_{z(x^2-y^2)}$ contribute to the $i\sigma^z$ term. The projected $f$--$d$ hybridization amplitudes evaluate to
\begin{equation}
   (t^x_{fd},t^z_{fd})=\Phi\,(-41.58,-52.54)~\mathrm{meV}=(-38.72,-48.93)~\mathrm{meV}. 
\end{equation}

For a neighboring Te$_2$ $p_y$ orbital at $(j,m)$ with $j=i,i-a$ and $m=\mathrm A,\mathrm B$, all seven $5f$ orbitals contribute, giving the $\eta^\dagger_{i\mathrm Ls}p_{jm\sigma}$ coefficient
\begin{equation}
i\Phi\sum_\alpha t^0_{\alpha,p_y}(j,m)\,F_{\alpha\sigma,s} = (2\delta_{ij}-1)\bigl(t^{xz}_{fp,\mathrm Lm}I_{s\sigma}+i t^{xy}_{fp,\mathrm Lm}\sigma^x_{s\sigma}\bigr) + i t^\mathcal{I}_{fp,\mathrm Lm}\sigma^y_{s\sigma} + i t^{yz}_{fp,\mathrm Lm}\sigma^z_{s\sigma}.
\label{eq:sm-fp-amplitudes}
\end{equation}
The projected $f-p$ hybridization amplitude is evaluated to, 
\begin{equation}
(t^\mathcal{I}_{fp,\mathrm{LA}},t^{xz}_{fp,\mathrm{LA}},t^{xy}_{fp,\mathrm{LA}},t^{yz}_{fp,\mathrm{LA}}) =\Phi\,(-18.06,\ 21.01,\ 37.48,\ -28.80)~\mathrm{meV} =(-16.82,\ 19.56,\ 34.90,\ -26.83)~\mathrm{meV}.
\label{eq:sm-fp-values}
\end{equation}

\section{Symmetry analysis on $f-d$ and $f-p$ hybridization}

In this section, we show how the hybridization appears as invariant to the $D_{2h}$ point group symmetry and establish which hopping channel dominates the $g-$tensor for each region on the Fermi-surface. To derive the allowed hybridization terms, it is useful to study how the wavefunctions transform under the operations of the \(D_{2h}\) symmetry group. Projecting the twofold rotations onto the lowest Kramers doublet gives
\begin{equation}
\langle f^3_{\Gamma_{5u},s}\lvert  C_{2\alpha }\lvert  f^3_{\Gamma_{5u},s'}\rangle
=\chi_{A_u}(C_{2\alpha })(-i\sigma^\alpha )_{ss'}.
\label{eq:f3-doublet-symmetry}
\end{equation}
where \(C_{2\alpha}\equiv e^{-i\pi J_\alpha}\) is the $\pi$-rotation about the \(\alpha \) axis and \(-i\sigma^\alpha \) acts on the doublet subspace. The characters are \(\bigl(\chi_{A_u}(C_{2x}),\chi_{A_u}(C_{2y}),\chi_{A_u}(C_{2c})\bigr)=(+1,+1,+1)\), as stated in the character table in Table \ref{tab:sm-double-d2h}. These characters specify how the wavefunction transforms after factoring out the spinor rotation. For the $p_y$ and $d_{z^2}$ orbitals, we obtain the following
\begin{equation}
\begin{aligned}
    \langle d_{z^2,s}\lvert  C_{2\alpha }\lvert  d_{z^2,s'}\rangle
=\chi_{A_g}(C_{2\alpha })(-i\sigma^\alpha )_{ss'},\\
\langle p_{y,s}\lvert  C_{2\alpha }\lvert  p_{y,s'}\rangle
=\chi_{B_{2u}}(C_{2\alpha })(-i\sigma^\alpha )_{ss'}.
\end{aligned}
\label{eq:d-p-doublet-symmetry}
\end{equation}
In this case, the characters are  \(\bigl(\chi_{A_g}(C_{2x}),\chi_{A_g}(C_{2y}),\chi_{A_g}(C_{2c})\bigr)=(+1,+1,+1)\) and  \(\bigl(\chi_{B_{2u}}(C_{2x}),\chi_{B_{2u}}(C_{2y}),\chi_{B_{2u}}(C_{2c})\bigr)=(-1,+1,-1)\). Their basis matrices and the bond geometry determine the projected hopping.
\\

To derive the effective hybridization, we project the spin-preserving single-particle $f$--$d$ and $f$--$p$ hopping onto the charge-fluctuation fermion $\eta$, as made explicit in Section \ref{sect:hopping-amplitudes}. Keeping nearest-neighbor U--U bonds along the $a$ and $c$ axes, the $f$--$d$ hybridization Hamiltonian is
\begin{equation}
\begin{aligned}
H_{fd}
&=t_{fd}^{x}\sum_{i,l,s,s'}(i\sigma^x)_{ss'}
\bigl(\eta^\dagger_{ils}d_{i+a,ls'}
-\eta^\dagger_{ils}d_{i-a,ls'}\bigr)
+\mathrm{h.c.}\\
&\quad+t_{fd}^{z}\sum_{i,s,s'}(i\sigma^z)_{ss'}
\bigl(\eta^\dagger_{i,\mathrm{L},s}d_{i,\mathrm{T},s'}
-\eta^\dagger_{i,\mathrm{T},s}d_{i,\mathrm{L},s'}\bigr)
+\mathrm{h.c.}
\end{aligned}
\label{eq:fd-projected-hopping}
\end{equation}
Here, $t_{fd}^{x}$ and $t_{fd}^{z}$ are real projected hopping parameters. An estimation of these parameters has been calculated in the previous section. The appearance of the non-trivial pseudospin--spin structure of the hybridization matrices, $i\sigma^x$ and $i\sigma^z$, is a consequence of the strong spin-orbit coupling intrinsic to the $f^2$ and $f^3$ multiplet wavefunctions. Although the microscopic hopping is spin preserving, its projection onto the charge-fluctuation fermion $\eta$ doesn't impose diagonal elements in the pseudospin--spin indices. The resulting matrix structure is constrained by the requirements that $H_{fd}$ is invariant under the $D_{2h}$ crystal symmetry generators, namely the two-fold rotations $C_{2\mu}$ and inversion $\mathcal{I}$, as well as under time reversal $\Theta$. We can explicitly demonstrate this invariance for a twofold rotation about the $c$ axis as follows.

Under $C_{2c}$, the upper ($\mathrm{T}$) and lower ($\mathrm{L}$) U sublattices are individually preserved, while the $a$-axis hopping direction is reversed. According to Eq.~\eqref{eq:f3-doublet-symmetry}, and using $\chi_{A_u}(C_{2c}) = \chi_{A_g}(C_{2c}) = 1$, the $\eta$ creation operator and $d$ annihilation operators will transform as:
\begin{align*}
    C_{2c}\eta^\dagger_{ils}C_{2c}^{-1} &=\sum_{s^\prime} \eta^\dagger_{ils^\prime}(-i\sigma^z)_{ss^\prime},\\
    C_{2c}d^\dagger_{i\pm a,ls}C_{2c}^{-1} &=\sum_{s^\prime} d^\dagger_{i\mp a,ls^\prime}(-i\sigma^z)_{ss^\prime},
\end{align*}

Applying these transformations to Eq.~\eqref{eq:fd-projected-hopping} yields
\begin{equation}
\begin{aligned}
C_{2c}H_{fd}C_{2c}^{-1}
&=t_{fd}^{x}\sum_{i,l,s,s',\sigma,\sigma'}
(-i\sigma^z)_{\sigma s}(i\sigma^x)_{ss'}
(i\sigma^z)_{s'\sigma'} 
\bigl(\eta^\dagger_{il\sigma}d_{i-a,l\sigma'}
-\eta^\dagger_{il\sigma}d_{i+a,l\sigma'}\bigr)
+\mathrm{h.c.}\\
&\quad +t_{fd}^{z}\sum_{i,s,s',\sigma,\sigma'}
(-i\sigma^z)_{\sigma s}(i\sigma^z)_{ss'}
(i\sigma^z)_{s'\sigma'}
\bigl(\eta^\dagger_{i,\mathrm{L},\sigma}d_{i,\mathrm{T},\sigma'}
-\eta^\dagger_{i,\mathrm{T},\sigma}d_{i,\mathrm{L},\sigma'}\bigr)
+\mathrm{h.c.}\\
&=t_{fd}^{x}\sum_{i,l,\sigma,\sigma'}
(-i\sigma^x)_{\sigma\sigma'}
\bigl(\eta^\dagger_{il\sigma}d_{i-a,l\sigma'}
-\eta^\dagger_{il\sigma}d_{i+a,l\sigma'}\bigr)
+\mathrm{h.c.}\\
&\quad+t_{fd}^{z}\sum_{i,\sigma,\sigma'}
(i\sigma^z)_{\sigma\sigma'}
\bigl(\eta^\dagger_{i,\mathrm{L},\sigma}d_{i,\mathrm{T},\sigma'}
-\eta^\dagger_{i,\mathrm{T},\sigma}d_{i,\mathrm{L},\sigma'}\bigr)
+\mathrm{h.c.}\\
&=H_{fd}.
\end{aligned}
\end{equation}
In the second equality, we have used the Pauli-matrix identity $(-i\sigma^\mu)(i\sigma^\nu)(i\sigma^\mu)=(2\delta_{\mu\nu}-1)i\sigma^\nu$. The sign acquired by the hybridization matrix $i \sigma^x$ thus compensates the reversal of the $a$-axis hopping direction and leaves the Hamiltonian invariant. This can be reproduced for the remaining two axes.

To examine the momentum dependence of the hybridization, we introduce the Fourier convention
\begin{equation}
    c_{ils}
    =
    \frac{1}{\sqrt{N}}
    \sum_{\mathbf{k}}
    e^{i\mathbf{k}\cdot\mathbf{R}_i}
    c_{\mathbf{k}ls},
    \qquad c=\eta,d,p.
    \label{eq:fourier-convention}
\end{equation}
where $\mathbf{R}_i$ denotes the Bravais lattice vector of the $i$th unit cell and $l$ labels the corresponding sublattice. Equation~\eqref{eq:fd-projected-hopping} then becomes
\begin{equation}
\begin{aligned}
    H_{fd}
    ={}&-2t_{fd}^{x}\sum_{\mathbf{k},l,s,s^\prime}
    \sin(k_a a)\,
    (\sigma^x)_{ss'}\eta_{\mathbf{k}ls}^\dagger
    d_{\mathbf{k}ls^\prime} +t_{fd}^{z}\sum_{\mathbf{k}} (i\sigma^z)_{ss^\prime}
    \left(
        \eta_{\mathbf{k}\mathrm{T}s}^\dagger d_{\mathbf{k}\mathrm{L}s^\prime}- \eta_{\mathbf{k}\mathrm{L}s}^\dagger d_{\mathbf{k}\mathrm{T}s^\prime}
    \right)
    +\mathrm{h.c.}.
\end{aligned}
\label{eq:fd-k-hop}
\end{equation}

The two pseudospin components therefore exhibit distinct momentum dependences. The $\sigma^z$ contribution is momentum independent, as it originates from intracell
hybridization, whereas the $\sigma^x$ contribution acquires a $\sin(k_a a)$ structure factor from the relative sign between the two $a$-axis bonds. Consequently, the $\sigma^x$ contribution vanishes at $k_a a=0$ and $\pi$, leaving only the $\sigma^z$ component. In contrast, near $k_a a=\pm\pi/2$, the $\sigma^x$ contribution is maximized and dominates the hybridization for $2|t_{fd}^{x}|> |t_{fd}^{z}|$. This momentum dependence is reflected in the magnetic response of the hybridized $d$-derived Fermi surface, as discussed in the main text.

The projected $f$--$p$ hybridization on the eight U--Te$_2$ bonds per primitive cell is
\begin{equation}
\begin{aligned}
H_{fp}={}&\sum_{\substack{i,l,m,s,s'\\j=i,i-a}}
\Bigl[(2\delta_{ij}-1)\bigl(t_{fp,lm}^{xz}I+i t_{fp,lm}^{xy}\sigma^x\bigr) +i t_{fp,lm}^{\mathcal{I}}\sigma^y+i t_{fp,lm}^{yz}\sigma^z\Bigr]_{ss'}
\eta^\dagger_{ils} p_{jms'}+\mathrm{h.c.}
\end{aligned}
\label{eq:fp-projected-hopping}
\end{equation}

Here, the additional index $m=\mathrm{A},\mathrm{B}$ labels the two Te$_2$ sublattices, with site $\mathrm{A}$ at positive $a$ and $b$ relative to the lower U site in the same cell. The index $j$ selects the nearest-neighbour cells, and $I$ is the identity in Kramers space. The superscripts on the real hopping amplitudes denote their spatial symmetries. Their signs depend on the sublattice indices $l$ and $m$ as dictated by the $D_{2h}$ operations. For example, exchanging the Te$_2$ sublattices ($\mathrm{A} \leftrightarrow \mathrm{B}$) corresponds to a mirror reflection $y \to -y$, which reverses the signs of the odd-in-$y$ amplitudes, yielding $t_{fp,l\mathrm{A}}^{xy} = -t_{fp,l\mathrm{B}}^{xy}$ and $t_{fp,l\mathrm{A}}^{yz} = -t_{fp,l\mathrm{B}}^{yz}$. Exchanging the U sublattices ($\mathrm{T} \leftrightarrow \mathrm{L}$) corresponds to a mirror reflection $z \to -z$, which reverses the signs of the odd-in-$z$ amplitudes, yielding $t_{fp,\mathrm{T}m}^{yz} = -t_{fp,\mathrm{L}m}^{yz}$ and $t_{fp,\mathrm{T}m}^{xz} = -t_{fp,\mathrm{L}m}^{xz}$.

Noting how the $p_y$ orbital transforms to rotations through Eq.~\eqref{eq:d-p-doublet-symmetry}, one can show through similar arguments to the $\mathcal{H}_{fd}$ derivation that each term is invariant to the two-fold rotation transformations and inversion. They are thus invariant to the $D_{2h}$ transformations.

Following the Fourier convention of
Eq.~\eqref{eq:fourier-convention}, we obtain
\begin{equation}
\begin{aligned}
    H_{fp} = 2i\sum_{\mathbf{k},l,m}
    e^{-ik_a a/2}\eta_{\mathbf{k}l}^\dagger
    \Bigg[
        &\sin\left(\frac{k_a a}{2}\right)
        \left(t_{fp,lm}^{xz}I
        +it_{fp,lm}^{xy}\sigma^x\right) +\cos\left(\frac{k_a a}{2}\right) \left(t_{fp,lm}^{\mathcal{I}}\sigma^y
        +t_{fp,lm}^{yz}\sigma^z\right)\Bigg]p_{\mathbf{k}m}+\mathrm{h.c.}
\end{aligned}
\label{eq:fp-k-hop}
\end{equation}

The interference between intra- and intercell hopping processes thus gives rise to distinct momentum dependences: the $I$ and $\sigma^x$ terms acquire a sine structure factor, whereas the $\sigma^y$ and $\sigma^z$ terms acquire a cosine structure factor.

To understand which hybridization terms dominate on the Fermi surface, we introduce the symmetric and antisymmetric combinations of the Te$_2$ orbitals,
\begin{equation}
    p_{\mathbf{ks}}^{(\pm)}
    =\frac{1}{\sqrt{2}}
    \left(p_{\mathbf{k}\mathrm{A}s}
    \pm p_{\mathbf{k}\mathrm{B}s}\right).
\end{equation}
Using the symmetry relations of the $t^\alpha_{fp,lm}$ hopping parameters, the hybridization becomes
\begin{equation}
\begin{aligned}
    H_{fp}
    =2\sqrt{2}i\sum_{\mathbf{k},l,s,s^\prime}
    e^{-ik_a a/2}
    &\Bigg\{
        \left[
            t_{fp,l\mathrm{A}}^{xz}
            \sin\left(\frac{k_a a}{2}\right)I
            +t_{fp,l\mathrm{A}}^{\mathcal{I}}
            \cos\left(\frac{k_a a}{2}\right)\sigma^y
        \right]_{ss^\prime}\eta^\dagger_{\mathbf{k}ls}p^{(+)}_{\mathbf{k}s^\prime}\\
    &+\left[
            it_{fp,l\mathrm{A}}^{xy}
            \sin\left(\frac{k_a a}{2}\right)\sigma^x
            +t_{fp,l\mathrm{A}}^{yz}
            \cos\left(\frac{k_a a}{2}\right)\sigma^z
        \right]_{ss^\prime}\eta^\dagger_{\mathbf{k}ls}p^{(-)}_{\mathbf{k}s^\prime}
    \Bigg\}+\mathrm{h.c.}
\end{aligned}
\label{eq:fp-sym-asym-hopping}
\end{equation}

The symmetric Te$_2$ combination therefore hybridizes with the $\eta$ fermions exclusively through the $I$ and $\sigma^y$ terms, while the antisymmetric combination hybridizes through the $\sigma^x$ and $\sigma^z$ terms. The predominantly symmetric character of the Te$_2$ states on the Fermi surface thus explains the dominance of the former two contributions. In particular, at $k_a=0$, the $I$ contribution vanishes due to destructive interference between intra- and intercell hopping processes, leaving only the $\sigma^y$ term in the symmetric channel. Away from $k_a=0$, the $I$ contribution becomes finite as the $\sigma^y$ contribution decreases.

\section{Clogston estimate of Pauli-limited critical field}

The superconducting-to-metal transition occurs at a critical field $H_{P,\nu}$ along the $\nu=a,b,c$ axis when the normal-state and superconducting free energies coincide. Retaining only the Pauli magnetic energy in the normal-state free energy $F_N(H)$ and the condensation energy in the superconducting free energy $F_{\mathrm{SC}}$,
\begin{equation}
    F_{\mathrm{SC}} - F_{N}(H_{P,\nu}) = -\frac{1}{4} \mathcal{N}(\mu) \Delta(0)^2 + \frac{1}{2}\mathcal{N}(\mu) \left( \frac{g_{\mathrm{FS},\nu} \mu_B \mu_0 H_{P,\nu}}{2} \right)^2 = 0,
    \label{eq:free-energy-clogston}
\end{equation}
where $\mathcal{N}(\mu)$ is the total density of states (both spins) at the chemical potential and $\Delta(0)$ is the zero-temperature superconducting gap. We define an effective Fermi-surface-averaged $g$-factor $g_{\mathrm{FS},\nu}$ from the $\mathbf{k}$-dependent $g$-tensor $g_{n\mathbf{k}\nu}$, 
\begin{equation}
    g^2_{\mathrm{FS},\nu} = \frac{\sum_{n,\mathbf{k}} g^2_{n\mathbf{k}\nu} \delta(\epsilon_{n\mathbf{k}}-\mu)}{\sum_{n,\mathbf{k}} \delta(\epsilon_{n\mathbf{k}}-\mu)}.
    \label{eq:g-FS}
\end{equation}
Integrating over the three-dimensional Fermi-surface, we obtain $(g_{\mathrm{FS},a},g_{\mathrm{FS},b},g_{\mathrm{FS},c})=(1.295,0.377,0.596)$. Solving Eq.~\eqref{eq:free-energy-clogston} for $H_{P,\nu}$ gives the critical field along each axis,
\begin{equation}\label{eq:crit-field-clogston}
 \mu_0H_{P,\nu} = \frac{\sqrt{2}\,\Delta(0)}{g_{\mathrm{FS},\nu}\mu_B}.
\end{equation}

Using the BCS zero-temperature gap $\Delta(0)$ corresponding to $T_c = 2\text{ K}$ in Eq.~\eqref{eq:crit-field-clogston} yields the conventional Clogston--Pauli estimates $\mu_0 H_{P,\nu} = (5.73,\, 19.69,\, 12.47)\text{ T}$ along $(a,b,c)$.

\appendix

\section{Character table of \texorpdfstring{$D_{2h}$}{D2h} group}

The operations of $D_{2h}$ are the identity $E$, twofold rotations $C_{2\mu}$, inversion $\mathcal I$, and mirrors $M_\mu=\mathcal I C_{2\mu}$, where $\mu=a,b,c$ specifies the rotation axis or mirror normal; thus $M_c$ reflects across the $ab$ plane. Table~\ref{tab:sm-double-d2h} lists the characters, or traces of the representation matrices. All eight irreducible representations are one-dimensional; $g$ and $u$ denote even and odd inversion parity. The $f^2$ singlet belongs to $A_g$, and the orbital $p_y$ to $B_{2u}$.

\begin{table}[h!]
\centering
\caption{Character table of $D_{2h}$. Characters at $E$ give the representation dimensions. Bars denote multiplication by $\overline E$, including $\overline{\mathcal I}=\overline E\mathcal I$.}
\label{tab:sm-double-d2h}
\renewcommand{\arraystretch}{1.15}
\begin{tabular*}{\textwidth}{@{\extracolsep{\fill}}c*{10}{c}@{}}
\toprule
 & $E$ & $\overline E$ & $2C_{2c}$ & $2C_{2b}$ & $2C_{2a}$ & $\mathcal I$ & $\overline{\mathcal I}$ & $2M_c$ & $2M_b$ & $2M_a$ \\
\midrule
$A_g$    & $1$ & $1$ & $1$  & $1$  & $1$  & $1$  & $1$  & $1$  & $1$  & $1$  \\
$B_{1g}$ & $1$ & $1$ & $1$  & $-1$ & $-1$ & $1$  & $1$  & $1$  & $-1$ & $-1$ \\
$B_{2g}$ & $1$ & $1$ & $-1$ & $1$  & $-1$ & $1$  & $1$  & $-1$ & $1$  & $-1$ \\
$B_{3g}$ & $1$ & $1$ & $-1$ & $-1$ & $1$  & $1$  & $1$  & $-1$ & $-1$ & $1$  \\
$A_u$    & $1$ & $1$ & $1$  & $1$  & $1$  & $-1$ & $-1$ & $-1$ & $-1$ & $-1$ \\
$B_{1u}$ & $1$ & $1$ & $1$  & $-1$ & $-1$ & $-1$ & $-1$ & $-1$ & $1$  & $1$  \\
$B_{2u}$ & $1$ & $1$ & $-1$ & $1$  & $-1$ & $-1$ & $-1$ & $1$  & $-1$ & $1$  \\
$B_{3u}$ & $1$ & $1$ & $-1$ & $-1$ & $1$  & $-1$ & $-1$ & $1$  & $1$  & $-1$ \\
\midrule
$\Gamma_{5g}$ & $2$ & $-2$ & $0$ & $0$ & $0$ & $2$  & $-2$ & $0$ & $0$ & $0$ \\
$\Gamma_{5u}$ & $2$ & $-2$ & $0$ & $0$ & $0$ & $-2$ & $2$  & $0$ & $0$ & $0$ \\
\bottomrule
\end{tabular*}
\end{table}

\bibliography{cites}
\bibliographystyle{apsrev4-2}